\documentclass[final,3p,times]{elsarticle}

\usepackage{amsmath,amssymb,amsfonts}
\usepackage{bm}
\usepackage{graphicx}
\PassOptionsToPackage{hyphens}{url}
\usepackage{hyperref}
\hypersetup{hidelinks}
\usepackage{array}      
\usepackage{booktabs}
\usepackage{longtable}  
\usepackage{rotating}
\usepackage{siunitx}
\usepackage{xcolor}
\usepackage{lineno}
\usepackage{caption}
\usepackage[capitalise,noabbrev]{cleveref}
\crefformat{appendix}{#2#1#3}
\Crefformat{appendix}{#2#1#3}
\usepackage{placeins}  
\usepackage{float}     

\newcommand{\Fbar}{\bar{\bm{F}}}
\newcommand{\Hbar}{\bar{\bm{H}}}
\newcommand{\Bbar}{\bar{\bm{B}}}
\newcommand{\Pbar}{\bar{\bm{P}}}

\newcommand{\mF}{\bm{F}}
\newcommand{\mH}{\bm{H}}          
\newcommand{\mB}{\bm{B}}          
\newcommand{\hsp}{\bm{h}}         
\newcommand{\bsp}{\bm{b}}         
\newcommand{\mP}{\bm{P}}
\newcommand{\mC}{\bm{C}}
\newcommand{\mI}{\bm{I}}
\newcommand{\mR}{\bm{R}}
\newcommand{\mK}{\bm{K}}
\newcommand{\uvec}{\bm{u}}
\newcommand{\phivec}{\bm{\varphi}}

\newcommand{\Kuu}{\mK_{uu}}
\newcommand{\Kuphi}{\mK_{u\varphi}}
\newcommand{\Kphiu}{\mK_{\varphi u}}
\newcommand{\Kphiphi}{\mK_{\varphi\varphi}}
\newcommand{\avg}[1]{\left\langle #1 \right\rangle}

\journal{Computer Methods in Applied Mechanics and Engineering\hspace{0.6em}}

\begin{document}

\begin{frontmatter}

\title{A differentiable, coupled finite-strain homogenisation framework for magnetorheological elastomer composites}

\author[cityuk]{Pantea Afshari}

\author[cityuk]{Sanghamitra Sethi}

\author[cityuk]{Asa Hilton Barber}

\author[qmul]{Sathiskumar Anusuya Ponnusami\corref{cor1}}
\ead{s.a.ponnusami@qmul.ac.uk}
\cortext[cor1]{Corresponding author}

\affiliation[cityuk]{
    organization={Department of Engineering, School of Science \& Technology, City St George's, University of London},
    addressline={Northampton Square},
    city={London},
    postcode={EC1V 0HB},
    country={United Kingdom}
}

\affiliation[qmul]{
    organization={School of Engineering and Materials Science, Queen Mary University of London},
    addressline={Mile End Road},
    city={London},
    postcode={E1 4NS},
    country={United Kingdom}
}

\begin{abstract}
Magnetorheological elastomers (MREs) combine the flexibility of an elastomeric matrix with magnetic functionality arising from embedded magnetisable particles. Predicting their effective behaviour requires resolving the coupled mechanical and magnetic interactions within the microstructure, while multiscale simulations additionally require consistent loading sensitivities. This work brings both requirements together in a nonlinear differentiable finite-element framework for periodic MRE representative volume elements under plane-strain conditions. A staggered nonlinear solver computes the homogenised magneto-mechanical response, while a fully coupled adjoint formulation differentiates the converged equilibrium to recover the mechanical, magnetic and cross-coupling sensitivities. The forward response is verified against COMSOL Multiphysics under mechanical, magnetic and coupled loading, with median relative errors not exceeding $2.2\,\%$ for the compared homogenised stress components. The sensitivities are cross-checked algebraically against direct differentiation and independently assessed using multilevel central finite differences. The finite-difference assessment shows that the estimates require a tighter nonlinear-solver tolerance to agree with the adjoint results, whereas the adjoint sensitivities remain stable across the tested tolerance range. The adjoint approach therefore offers two computational advantages over finite differences: it recovers the coupled tangent from a single converged state without repeated perturbed nonlinear solves, and it avoids the additional cost of tighter convergence needed for accurate finite-difference sensitivities in the tested cases. The framework thus combines verified nonlinear homogenised responses with stable, computationally efficient loading sensitivities, providing a basis for applications in multiscale simulation, inverse loading analysis and future derivative-enriched constitutive modelling.
\end{abstract}


\end{frontmatter}

\section{Introduction}
\label{sec:intro}

Magnetorheological elastomers (MREs) consist of magnetisable particles dispersed in a compliant polymer matrix. An applied magnetic field changes the forces acting on these particles and, consequently, the mechanical response of the composite. This behaviour makes MREs useful for adaptive vibration isolators, variable-stiffness structures and soft actuators~\citep{ChoiWereley2022, Masaid2023, Bose2021, Chung2021}. Predicting their effective response requires accounting for interactions between mechanical and magnetic fields within the microstructure. These interactions depend on particle size, volume fraction and spatial arrangement, together with differences in the mechanical and magnetic properties of the particles and matrix~\citep{Danas2017, Metsch2019, Zabihyan2018}. As the composite deforms, changes in particle positions and the surrounding geometry affect the local magnetic fields and forces. These forces, in turn, contribute to further deformation. A model must capture this two-way coupling to describe the effective magneto-mechanical response under finite deformation.

Different modelling approaches have been utilised to understand the effective magneto-mechanical response of magneto-active composites. At the macroscopic level, phenomenological continuum models are commonly used to represent the composite as an equivalent homogeneous material. These models describe the coupled response through constitutive free-energy functions and effective material parameters~\citep{Hossain2025, Ghosh2026survey, Ghosh2026shells}. These approaches have been shown to efficiently capture nonlinear and finite deformation behaviour. However, the influence of particle concentration, size, arrangement and morphology is represented implicitly through constitutive assumptions and calibrated parameters. Any change in the microstructure therefore generally requires identifying additional parameters or explicit microstructure--parameter relations. Such an approach does not allow direct prediction of how particulate architecture influences the homogenised response. Microstructure-resolved computational homogenisation, on the other hand, provides a more direct alternative by explicitly representing the constituent phases and their spatial arrangement within a representative volume element (RVE). In turn, such models allow the effective mechanical and magnetic behaviour to naturally emerge from the local coupled fields.

Existing RVE-based studies of MREs differ in three key respects: the completeness of the coupled physics, the range over which the formulation has been demonstrated, and the extent of independent verification. Reduced models use ad hoc assumptions that ignore part of the fully nonlinear problem, for instance, through constant permeability~\citep{Zabihyan2018}, small-strain piezomagnetism~\citep{Eraslan2022}, one-way magnetic forcing~\citep{Feng2025}, or purely magnetostatic treatment~\citep{Kiarie2022}. Other studies do account for nonlinear magnetisation and finite deformation but simplify the coupling. \citet{Xia2022}, for example, model three-dimensional particle chains at large shear but they transfer magnetic loading through a Kelvin body force rather than a fully coupled magneto-mechanical stress and homogenise only one mechanical stress component. In another work, \citet{KiarieJiles2020} impose magnetic loading through Maxwell-stress tractions at particle boundaries. More comprehensive finite-element formulations incorporating magneto-mechanical coupling have also been developed~\citep{Metsch2019, MorenoMateos2023, Danas2024, Spencer2026}. However, these studies generally demonstrate their formulations over relatively limited ranges of microstructure, deformation, magnetic field or coupled loading. Systematic testing of robustness across the full nonlinear regime is not demonstrated. \citet{Metsch2019} reach magnetic saturation but use statistically restricted cells, whereas \citet{KalinaIJSS2020} provide the broadest microstructural investigation with 300 particles per RVE and volume fractions of 10--40\,\%, five independent realisations and multiple combined and rotated-field loading paths. But the simulations remain at modest deformation and predominantly within the linear magnetisation regime. Conversely, \citet{Spencer2026} demonstrate a fully nonlinear formulation, but only on three fixed low-volume-fraction microstructures without multiple statistically independent random realisations; \citet{MorenoMateos2023} considers several RVEs at a single volume fraction and \citet{Danas2024} studies larger random particle systems and several realisations without systematically combining broad microstructural variation with large deformation, magnetic saturation and diverse coupled loading paths. An important gap therefore remains between microstructural breadth and nonlinear operating range. Moreover, among the studies reviewed here, none independently verifies the complete coupled homogenised magneto-mechanical response against a separate numerical implementation. Existing assessments rely mainly on internal consistency or convergence checks, fitted macroscopic models, calibrated constitutive inputs, or limited experimental comparisons. In essence, the studies do not directly validate the complete homogenised mechanical and magnetic response. The challenge here is therefore to demonstrate robust, fully-coupled nonlinear homogenisation across statistically varied microstructures, large deformation, magnetic saturation and combined loading paths, while independently verifying both the homogenised mechanical and magnetic responses.

A complete nonlinear homogenisation framework must provide the effective magneto-mechanical response and describe how it changes with the imposed deformation and magnetic field. These sensitivities form the coupled homogenised tangent operators, which relate small changes in loading to changes in the effective response and support consistent nonlinear solution at the macroscopic scale. Recent magneto-mechanical studies have obtained such derivative information through different numerical approaches. In the fully coupled $\text{FE}^{2}$ framework of \citet{Zabihyan2020}, the macroscopic tangent required by the macroscale Newton solver is constructed from perturbations of the imposed mechanical and magnetic loading and the resulting homogenised response. \citet{Bohm2021} obtain coupled effective moduli through characteristic unit-load homogenisation problems; however, their formulation is limited to infinitesimal strain and linear constitutive behaviour, so the moduli arise from linear cell solutions rather than differentiation of a nonlinear equilibrium problem. Consistent magneto-mechanical tangents have also been derived from nonlinear constitutive models for finite-element implementation~\citep{WangIJP2023}. In these models, the tangents are obtained by differentiating a closed-form macroscopic energy function. They therefore have no explicit microstructural information, as they are not derived from a homogenisation problem. \citet{Spencer2026} use automatic differentiation to construct the local constitutive tangents required by their coupled RVE solver. However, they do not provide a detailed procedure for differentiating the converged RVE solution to obtain the sensitivities of the homogenised response to the imposed macroscopic loading. Therefore, the existing studies obtain derivative information through loading perturbations, linear characteristic problems, or differentiation of local constitutive laws, rather than directly differentiating the nonlinear homogenised response with respect to the imposed macroscopic loading.

As compared to finite-difference sensitivity calculations, which require repeated perturbed RVE solutions and can be affected by the choice of perturbation size, analytical sensitivity methods differentiate the converged equilibrium itself and thus require no further nonlinear solves. This analytical approach can take two forms, direct and adjoint differentiation. In the direct approach, the converged microscopic equilibrium equations are differentiated with respect to each prescribed input, as demonstrated in nonlinear $\text{FE}^{2}$ and computational homogenisation~\citep{Zupan2020, Lopes2021, Lopes2022}, although the computational effort increases with the number of input variables. Adjoint sensitivity analysis solves a transposed equilibrium problem, requiring one solve for each output rather than each input. This can reduce the computational cost when the number of parameters or loading variables exceeds the number of outputs of interest. Adjoint formulations have also been used to calculate sensitivities to microstructure design variables in mechanical problems~\citep{Acar2019, KimYun2020, Behrou2021, Jodicke2022}. However, to the best of the authors' knowledge, a unified framework that explicitly develops both direct and adjoint formulations for the complete homogenised loading tangent of a fully coupled nonlinear magneto-mechanical RVE has not yet been reported in the literature.

This work addresses these gaps by combining microstructural finite-element homogenisation and sensitivity analysis in a single differentiable framework for MREs. The forward formulation accounts for finite deformation, nonlinear magnetic behaviour and two-way magneto-mechanical coupling. It can handle mesh-resolved two-phase RVEs with different particle arrangements, sizes and volume fractions, subject to the implemented periodic boundary conditions. Once the RVE solution has converged, direct and adjoint sensitivity formulations are used to differentiate the equilibrium problem and obtain the complete coupled loading tangent
\begin{equation}
\label{eq:full-block-tangent}
\frac{\partial(\Pbar, \Bbar)}{\partial(\Fbar, \Hbar)} \;=\;
\begin{bmatrix}
\dfrac{\partial\Pbar}{\partial\Fbar} &
\dfrac{\partial\Pbar}{\partial\Hbar} \\[4pt]
\dfrac{\partial\Bbar}{\partial\Fbar} &
\dfrac{\partial\Bbar}{\partial\Hbar}
\end{bmatrix}.
\end{equation}
The formulation is developed for two-dimensional plane strain, and the four blocks of this matrix contain the mechanical, magnetic and cross-coupling responses.

\begin{figure}[!t]
\centering
\includegraphics[width=0.833\linewidth]{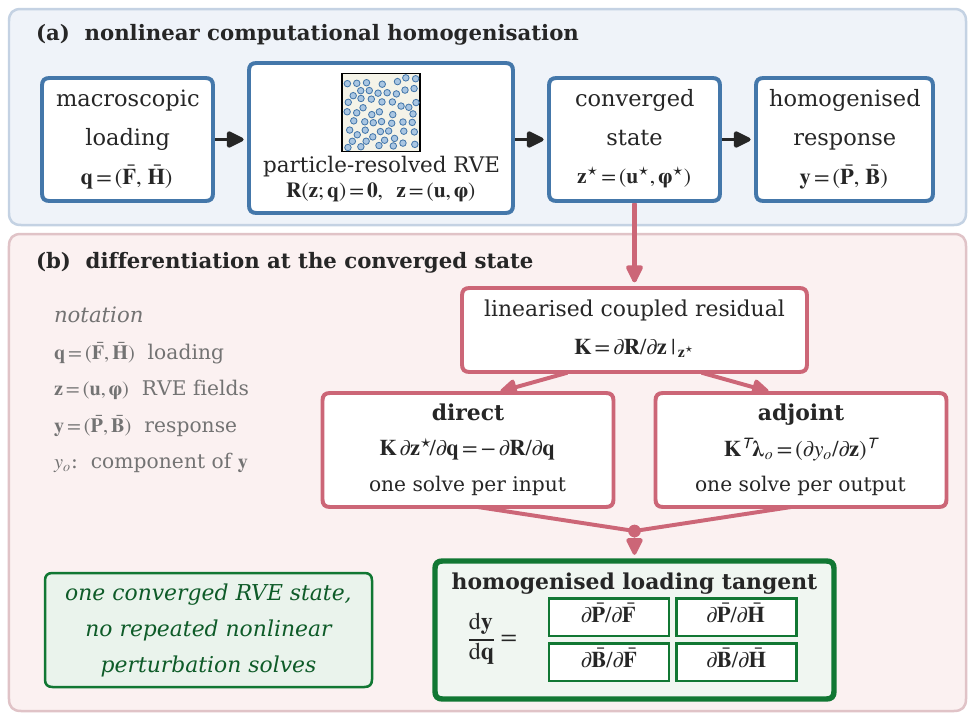}
\caption{Overview of the differentiable computational-homogenisation framework. (a)~The nonlinear forward problem maps the imposed macroscopic deformation and magnetic field to the homogenised stress and magnetic induction. (b)~Linearisation of the complete coupled RVE equilibrium at the converged state then provides the homogenised loading tangent through direct or adjoint sensitivity analysis, without repeated nonlinear perturbation solutions.}
\label{fig:workflow}
\end{figure}

\Cref{fig:workflow} shows the two stages of the framework. In \cref{fig:workflow}(a), the macroscopic deformation gradient $\Fbar$ and magnetic field $\Hbar$ are applied to the particle-resolved RVE. The coupled microscopic fields are then solved to obtain the converged state and the homogenised stress $\Pbar$ and magnetic induction $\Bbar$. \Cref{fig:workflow}(b), on the other hand, shows how the loading tangent is calculated from this state by linearising the complete coupled equilibrium equations. Direct differentiation requires one linear solve per input, while adjoint differentiation requires one transposed linear solve per output. Both approaches yield the same constitutive sensitivity operator from a single converged RVE state, without additional nonlinear solves for perturbed loading.

\FloatBarrier

This work makes three main contributions. First, it develops a finite-strain, particle-resolved magneto-mechanical homogenisation framework for nonlinear mechanical, magnetic and combined loading. The homogenised forward response is independently verified against COMSOL Multiphysics~\citep{COMSOL} along representative pure and coupled loading paths. Second, the converged RVE equilibrium is differentiated using fully coupled direct and adjoint sensitivity analyses to obtain the complete homogenised constitutive Jacobian for the selected loading variables. Third, direct--adjoint consistency checks and multilevel end-to-end finite differences are combined to assess the accuracy, robustness and practical limitations of the computed sensitivities.

The rest of this paper is structured as follows. In \cref{sec:rve}, the magneto-mechanical RVE formulation is described including finite-strain kinematics, constitutive equations, microstructure generation, discretisation, periodic boundary conditions and homogenised outputs. \Cref{sec:forward} describes the staggered nonlinear forward solver and the convergence criteria used. Further information on the convergence metrics and adaptive load stepping can be found in \cref{app:forward}. \Cref{sec:adjoint} defines the macroscopic sensitivity problem. This section also includes the derivation of the direct and adjoint formulations and details about how the fully coupled tangent is formed. \Cref{sec:verification} considers the choice of RVE size, verification using COMSOL, sensitivity accuracy, effect of loading state and computational cost. \Cref{sec:discussion} discusses the limitations, scope and potential extensions of the framework. Lastly, \cref{sec:conclusion} presents the conclusions.

\section{Magneto-mechanical RVE formulation}
\label{sec:rve}

\subsection{Kinematics and magnetic field measures}
\label{sec:rve:kin}

A periodic two-dimensional representative volume element $\Omega_{0}$ is considered, consisting of an elastomeric matrix $\Omega_{0}^{m}$ and dispersed magnetisable inclusions $\Omega_{0}^{p}$. The analysis is performed under plane-strain conditions: the fields are independent of the out-of-plane coordinate, the out-of-plane displacement vanishes, and the deformation gradient satisfies $F_{33}=1$, with zero out-of-plane shear components. The three-dimensional constitutive laws of the matrix and particles are evaluated subject to these kinematic constraints. This two-dimensional idealisation enables the in-plane, microstructure-resolved magneto-mechanical response to be investigated at a computational cost suitable for repeated homogenisation and sensitivity calculations, consistent with the approach adopted in previous numerical studies of MREs~\citep{Kalina2024}.

Let $\bm{X}\in\Omega_{0}$ denote the position of a material point in the reference configuration and $\bm{x}$ its position in the current configuration, so that the displacement field is $\uvec(\bm{X})=\bm{x}-\bm{X}$. The local deformation gradient $\mF$, which describes the change in the material neighbourhood between the reference and current configurations, is
\begin{equation}
\label{eq:rve-kinematics}
\mF
=
\frac{\partial\bm{x}}{\partial\bm{X}}
=
\mI+\nabla_{X}\uvec,
\qquad
J=\det\mF>0,
\qquad
\mC=\mF^{\mathsf T}\mF .
\end{equation}
Here, $\mI$ is the identity tensor, $\nabla_{X}$ denotes differentiation with respect to the reference coordinates, $J$ is the local volume ratio, and $\mC$ is the in-plane right Cauchy--Green deformation tensor. The tensors $\mF$, $\mC$ and $\mI$ denote the in-plane $2\times2$ quantities, while the three-dimensional constitutive invariants are evaluated with $C_{33}=F_{33}^{2}=1$, so that the first invariant reads $I_{1}=\operatorname{tr}\mC+1$.

In the absence of free electric currents, the magnetic field is represented by a scalar magnetic potential $\varphi(\bm{X})$ defined over the reference RVE. The magnetic field associated with the reference configuration is obtained from the potential gradient as
\begin{equation}
\label{eq:field-defs}
\mH=-\nabla_{X}\varphi .
\end{equation}
The corresponding spatial magnetic field in the deformed configuration is
\begin{equation}
\label{eq:h-pushforward}
\hsp=\mF^{-\mathsf T}\mH ,
\end{equation}
where $\mF^{-\mathsf T}$ is the inverse transpose of the deformation gradient. If $\bsp$ denotes the spatial magnetic induction determined by the phase-dependent magnetic constitutive law introduced in \cref{sec:rve:constitutive}, the corresponding magnetic induction in the reference configuration is
\begin{equation}
\label{eq:B-pullback}
\mB=J\,\mF^{-1}\bsp .
\end{equation}
Therefore, $(\mH,\mB)$ denote the magnetic field and induction associated with the reference configuration, whereas $(\hsp,\bsp)$ denote their spatial counterparts. The scalar-potential description and the transformations between these field measures follow established finite-strain magneto-mechanical formulations~\citep{Metsch2019,Danas2024}.

The macroscopic loading is described by the deformation gradient $\Fbar$ and magnetic field $\Hbar$. For each loading state $(\Fbar,\Hbar)$, the coupled RVE problem determines the local deformation and magnetic fields. The corresponding homogenised responses are the first Piola--Kirchhoff stress $\Pbar$ and magnetic induction $\Bbar$. Their periodic boundary conditions and volume-average definitions are presented separately in \cref{sec:rve:pbc,sec:rve:hillmandel}, respectively. The adopted macroscopic description is therefore the input--output map $(\Fbar,\Hbar)\longmapsto(\Pbar,\Bbar)$.

\subsection{Matrix and particle constitutive models}
\label{sec:rve:constitutive}

The elastomeric matrix is characterised by a compressible Neo-Hookean constitutive model~\citep{Holzapfel2000,SimoTaylor1991}, with the strain energy density given by
\begin{equation}
\label{eq:nh-energy}
\psi_{\mathrm{m}}(\mF)
=
C_{1}\left[J^{-2/3}\left(\operatorname{tr}\mC+1\right)-3\right]
+
\frac{1}{D_{1}}(J-1)^{2}.
\end{equation}
The deformation measures are defined in \cref{eq:rve-kinematics}. Two parameters characterise the distortional and volumetric responses. $C_{1}$ determines the initial shear modulus ($G_{\mathrm m}=2C_{1}$), whilst $D_{1}$ determines the bulk modulus ($K_{\mathrm m}=2/D_{1}$). Representative parameter values for a PDMS elastomer are used: $C_{1}=\SI{0.11}{\mega\pascal}$ and $D_{1}=\SI{0.02}{\per\mega\pascal}$. These give shear and bulk moduli of $G_{\mathrm m}=\SI{0.22}{\mega\pascal}$ and $K_{\mathrm m}=\SI{100}{\mega\pascal}$, respectively. The ratio $K_{\mathrm m}/G_{\mathrm m}\approx455$ places the matrix in the nearly incompressible regime.

Fully integrated low-order elements can suffer from volumetric locking when used for nearly incompressible materials. The mean-dilatation $F$-bar formulation~\citep{SouzaNeto1996} is therefore applied to the mechanical response of the matrix. The physical deformation gradient $\mF$ and its local determinant $J$ are retained in the magnetic constitutive relations and magneto-mechanical coupling terms. The formulation and its consistent tangent are presented in \cref{app:fbar}.

\begin{figure}[tbp]
\centering
\includegraphics[width=0.600\linewidth]{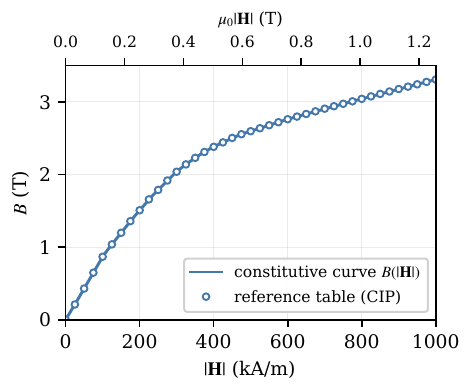}
\caption{Carbonyl-iron $B$--$H$ relation used for the particle phase, based on the measured magnetisation data of \citet{Marinica2016}. Symbols denote the tabulated data and the solid line denotes the constitutive curve used in the finite-element model.}
\label{fig:bh-curve}
\end{figure}

The carbonyl-iron particles are substantially stiffer than the surrounding matrix and therefore experience only small elastic strains. However, they can undergo finite rotations as the matrix deforms. Their mechanical behaviour is therefore represented by the Saint-Venant--Kirchhoff model
\begin{equation}
\label{eq:svk}
\begin{aligned}
&\bm{E}
=
\frac{1}{2}\left(\mC-\mI\right),
\\[2pt]
&\bm{S}_{\mathrm p}
=
\lambda_{\mathrm p}\operatorname{tr}(\bm{E})\mI
+
2\mu_{\mathrm p}\bm{E},
\\[2pt]
&\mP_{\mathrm p}^{\mathrm{mech}}
=
\mF\bm{S}_{\mathrm p}.
\end{aligned}
\end{equation}
Here, $\bm{E}$ is the Green--Lagrange strain tensor, $\bm{S}_{\mathrm p}$ is the second Piola--Kirchhoff stress, and $\mP_{\mathrm p}^{\mathrm{mech}}$ is the mechanical first Piola--Kirchhoff stress entering the reference-configuration equilibrium equation. The Saint-Venant--Kirchhoff model is an objective finite-strain version of isotropic linear elasticity. In the small-strain limit, it reduces to Hooke's law. This makes it suitable for the stiff particles, whose elastic strains remain small even when they undergo finite rotations. The particles are assigned a Young's modulus $E_{\mathrm p}=\SI{211}{\giga\pascal}$ and Poisson's ratio $\nu_{\mathrm p}=0.29$. From these properties, the Lam\'{e} parameters $\lambda_{\mathrm p}$ and $\mu_{\mathrm p}$ are calculated using standard isotropic-elasticity relations. Stiff carbonyl-iron particles have also been used in previous micromechanical MRE models~\citep{Danas2012}. The measured $B$--$H$ relation for carbonyl iron is expressed in terms of spatial magnetic quantities and is therefore evaluated using the spatial magnetic field defined in \cref{eq:h-pushforward}. The spatial magnetic induction is obtained from the phase-dependent constitutive relation
\begin{equation}
\label{eq:bh-const}
\bsp(\hsp)
=
\begin{cases}
\mu_{0}\hsp,
& \bm{X}\in\Omega_{0}^{\mathrm m},
\\[3pt]
B\!\left(\lVert\hsp\rVert\right)
\dfrac{\hsp}{\lVert\hsp\rVert},
& \bm{X}\in\Omega_{0}^{\mathrm p}.
\end{cases}
\end{equation}
Here, $\mu_{0}$ is the vacuum permeability. The matrix is assumed to be magnetically equivalent to vacuum. In the particles, the scalar function $B(\lVert\hsp\rVert)$ determines the magnitude of the magnetic induction. This function follows the $B$--$H$ relation shown in \cref{fig:bh-curve}, based on the measured magnetisation data reported by \citet{Marinica2016}. At $\lVert\hsp\rVert=0$, the particle relation is evaluated using its continuous zero-field limit. The resulting induction is then pulled back to the reference configuration using \cref{eq:B-pullback}.

The magnetic field contributes to mechanical equilibrium through the Maxwell--Minkowski stress, hereafter referred to as the Maxwell stress. In the spatial configuration, this contribution is
\begin{equation}
\label{eq:maxwell-cauchy}
\bm{\sigma}^{M}
=
\hsp\otimes\bsp
-
\frac{1}{2}
\left(\hsp\cdot\bsp\right)\mI.
\end{equation}
Since mechanical equilibrium is formulated in the reference configuration, the Maxwell stress is pulled back to obtain its first Piola--Kirchhoff form. The total stress entering the mechanical equilibrium equation is
\begin{equation}
\label{eq:P-tot-split}
\mP^{M}
=
J\bm{\sigma}^{M}\mF^{-\mathsf T},
\qquad
\mP^{\mathrm{tot}}
=
\mP^{\mathrm{mech}}
+
\mP^{M}.
\end{equation}
Here, $\mP^{\mathrm{mech}}$ is calculated using the Neo-Hookean $F$-bar formulation for the matrix and the Saint-Venant--Kirchhoff model for the particles. The Maxwell contribution is calculated in both the matrix and the particles, so that the heterogeneous magnetic field affects both the local and homogenised mechanical responses.

\subsection{RVE generation, discretisation and periodic constraints}
\label{sec:rve:microstructure}
\label{sec:rve:disc}
\label{sec:rve:pbc}

\begin{figure}[!t]
\centering
\includegraphics[width=0.650\linewidth]{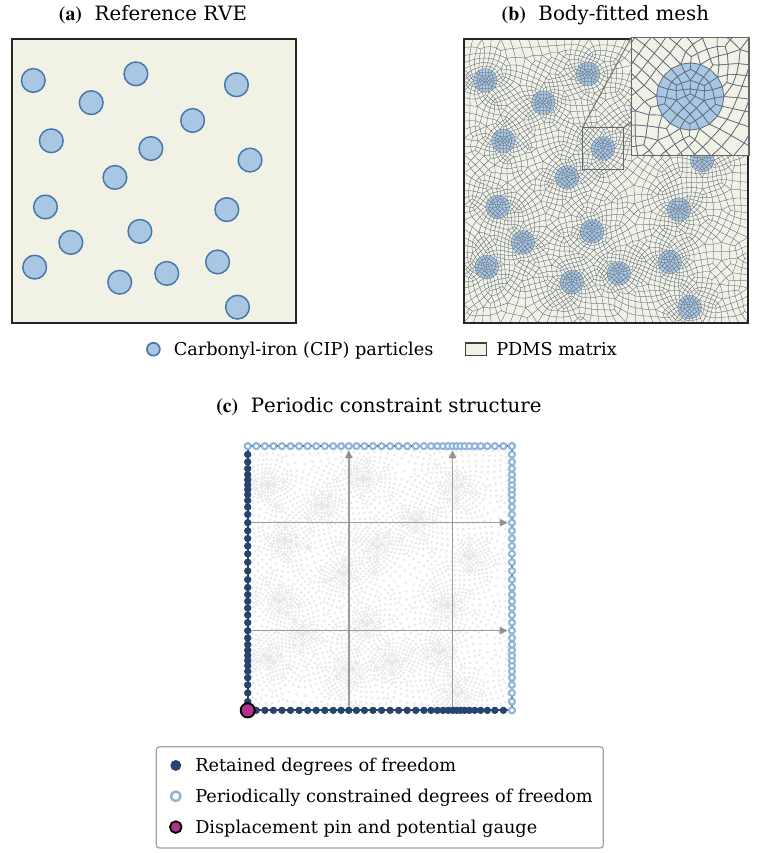}
\caption{Reference RVE and its discretisation: (a) carbonyl-iron particles embedded in a polydimethylsiloxane (PDMS) matrix; (b) body-fitted $Q_4$ mesh with an enlarged view of the particle--matrix interface; and (c) periodic constraint structure.}
\label{fig:rve-geom}
\end{figure}

Random configurations of particles are generated using a random sequential adsorption (RSA) algorithm~\citep{Schneider2022} by randomly sampling candidate particle positions and accepting them if the minimum centre-to-centre distance requirement, $2r_{\mathrm p}+d_{\min}$, is satisfied. The particle radius is denoted by $r_{\mathrm p}$, and $d_{\min}$ is the minimum surface-to-surface gap. This requirement ensures that particles do not overlap and that a finite matrix ligament remains between adjacent inclusions. It allows body-fitted finite-element meshes to be created.

The microstructure generator and finite-element solver are parameterised by particle arrangement, particle radius and particle volume fraction. A specific configuration with approximately $10\,\%$ particle volume fraction is chosen as the reference RVE in this work. All main forward-solver comparisons, sensitivity verification and computational-cost assessments are carried out using this configuration.

The RVE geometry is discretised using an unstructured body-fitted mesh generated with the open-source \texttt{Gmsh} library~\citep{GeuzaineRemacle2009}. Element edges align with the particle--matrix interfaces, ensuring that each element lies entirely within either the matrix or particle phase. Four-node quadrilateral ($Q_{4}$) elements are used with $2\times2$ Gaussian quadrature and bilinear shape functions $N_{a}(\bm{\xi})$ on each element $\Omega_{0}^{e}$, where $a=1,\dots,4$ and $\bm{\xi}\in[-1,1]^{2}$ denotes the local coordinates. The element centre corresponds to $\bm{\xi}=\bm{0}$. A mesh-size field is also applied based on the distance to the particle boundaries. This refines the mesh near these boundaries, with the element size increasing gradually through the matrix over a distance of $3r_{\mathrm p}$. The same mesh is used for the mechanical and magnetic problems, with each node having two displacement degrees of freedom and one scalar magnetic potential. Nodes on opposite boundaries match, allowing direct pairing of the corresponding degrees of freedom.

The macroscopic deformation gradient $\Fbar$ and referential magnetic field $\Hbar$ are prescribed through the displacement and magnetic-potential jumps between opposite boundaries, following the periodic magneto-mechanical boundary conditions of \citet{Zabihyan2018}. The periodic constraints are applied to pairs of corresponding points separated by the cell vector $\bm{L}_{i}$ as
\begin{equation}
\label{eq:pbc}
\begin{aligned}
\uvec(\bm{X}+\bm{L}_{i})-\uvec(\bm{X})
&=
(\Fbar-\mI)\bm{L}_{i},
\\
\varphi(\bm{X}+\bm{L}_{i})-\varphi(\bm{X})
&=
-\Hbar\cdot\bm{L}_{i},
\qquad i=1,2.
\end{aligned}
\end{equation}
Here, $\bm{L}_{1}$ and $\bm{L}_{2}$ connect corresponding points on the left--right and bottom--top boundaries, respectively. The displacement jump applies the deformation prescribed by $\Fbar$, while the remaining displacement fluctuations are periodic. Similarly, the potential jump imposes the macroscopic magnetic field $\Hbar$; its negative sign follows from the definition $\mH=-\nabla_{X}\varphi$.

At the discrete level, the complete vector of nodal unknowns is written as
\begin{equation}
\label{eq:pbc-split}
\bm{q}
=
\bm{T}\bm{q}_{r}
+
\bm{g}(\Fbar,\Hbar).
\end{equation}
The vector $\bm{q}$ contains all displacement and magnetic-potential degrees of freedom, while $\bm{q}_{r}$ contains only the independent unknowns. The matrix $\bm{T}$ maps the independent unknowns to the full vector and ensures that paired boundary fluctuations are equal. The vector $\bm{g}$ contains the prescribed displacement and magnetic-potential jumps from \cref{eq:pbc}. The matrix $\bm{T}$ describes the topology of boundary pairing, while $\bm{g}$ contains the dependence on macroscopic loading. Their entries and the resulting reduced system are given in \cref{app:pbc-matrix}. The displacement at one corner node is fixed to prevent rigid-body translation. The magnetic potential at the same node is prescribed to remove its arbitrary additive constant. The reference particle arrangement, body-fitted mesh and pairs of nodes on opposite boundaries are shown in \cref{fig:rve-geom}.

\subsection{Governing equations and weak formulation}
\label{sec:rve:weak}

For prescribed macroscopic loading, the local displacement and magnetic potential are determined by mechanical equilibrium and magnetic flux conservation. In the absence of body forces and free currents, the governing equations are
\begin{equation}
\label{eq:strong-form}
\mathrm{Div}_{X}\,\mP^{\mathrm{tot}} = \bm{0},
\qquad
\mathrm{Div}_{X}\,\mB = 0
\qquad \text{in } \Omega_{0}.
\end{equation}
The first equation expresses mechanical equilibrium with contributions from both mechanical and magnetic stresses. The second ensures conservation of magnetic flux. The curl-free condition on the magnetic field is automatically satisfied by the definition of the referential magnetic field, $\mH = -\nabla_{X}\varphi$, where the gradient is taken with respect to the reference coordinates $\bm{X}$. The governing equations are written in weak form to obtain the finite-element equations. The fields $\uvec$ and $\varphi$ are sought such that
\begin{align}
\label{eq:weak-mech}
\int_{\Omega_{0}} \mP^{\mathrm{tot}}(\uvec, \varphi) : \nabla_{X}\bm{\eta}\, dV_{0} &= 0, \\
\label{eq:weak-mag}
\int_{\Omega_{0}} \mB(\uvec, \varphi) \cdot \nabla_{X}\xi\, dV_{0} &= 0,
\end{align}
for all admissible virtual displacements $\bm{\eta}$ and virtual magnetic potentials $\xi$ satisfying homogeneous periodic constraints. Contributions from opposite boundaries cancel under the periodic boundary conditions. The problem is coupled because the total stress depends on the magnetic potential through the Maxwell stress, while the magnetic induction depends on deformation through $\mF$.

\subsection{Homogenised outputs and Hill--Mandel consistency}
\label{sec:rve:hillmandel}

For given macroscopic loading $(\Fbar, \Hbar)$, the homogenised responses are obtained by averaging over the reference volume of the RVE,
\begin{equation}
\label{eq:homogenised-outputs}
\Pbar = \frac{1}{|\Omega_{0}|}\int_{\Omega_{0}} \mP^{\mathrm{tot}}\, dV_{0},
\qquad
\Bbar = \frac{1}{|\Omega_{0}|}\int_{\Omega_{0}} \mB\, dV_{0}.
\end{equation}
These averages are evaluated using the converged displacement and magnetic-potential fields. The homogenised stress $\Pbar$ is the average total first Piola--Kirchhoff stress. It includes the mechanical and Maxwell contributions in both the matrix and particle phases. As no surrounding free-space region is included in the RVE, no external background Maxwell stress is subtracted. The homogenised induction $\Bbar$ is the average referential magnetic induction corresponding to the prescribed referential field $\Hbar$.

Consistency between the microscopic and macroscopic descriptions is expressed in the reference configuration, where the loading, weak equations and homogenised outputs are all defined. At equilibrium, the periodic boundary conditions in \cref{eq:pbc} give the mechanical and magnetic averaging identities
\begin{equation}
\label{eq:hillmandel}
\begin{aligned}
\avg{\mP^{\mathrm{tot}} : \delta\mF}_{0}
&= \Pbar : \delta\Fbar ,
\\[2pt]
\avg{\mB \cdot \delta\mH}_{0}
&= \Bbar \cdot \delta\Hbar .
\end{aligned}
\end{equation}
The averaging operator $\avg{\,\cdot\,}_{0}$ denotes averaging over the reference RVE volume, and $\delta\mF$ and $\delta\mH$ are admissible variations. Here we have written the periodic decomposition of \cref{eq:pbc} in variational form, so that $\delta\mF = \delta\Fbar + \nabla_{X}\delta\tilde{\uvec}$ and $\delta\mH = \delta\Hbar - \nabla_{X}\delta\tilde{\varphi}$, where $\tilde{\uvec}$ and $\tilde{\varphi}$ represent the periodic fluctuation fields. Substitution of these expressions into \cref{eq:hillmandel} results in the macroscopic terms reproducing the volume-averaged quantities defined in \cref{eq:homogenised-outputs}. The fluctuation contributions vanish by the mechanical and magnetic weak equations, \cref{eq:weak-mech,eq:weak-mag}. Alternatively, their boundary contributions cancel in pairs due to the periodic fluctuation fields together with anti-periodic tractions and normal magnetic fluxes. This same referential statement also provides the basis for the periodic magneto-mechanical boundary conditions of \citet{Zabihyan2018} applied in \cref{sec:rve:pbc}.

This result demonstrates the consistency of the volume-averaged quantities defined with respect to the reference volume. In the finite-element solution, these identities hold to within the equilibrium residual and the accuracy of numerical integration. Separately stating the mechanical and magnetic identities avoids choosing a particular conjugate pairing. However, if we combine them using the magneto-mechanical enthalpy convention, where $\mB$ is conjugate to $-\mH$, we recover the familiar single-power form $\mP^{\mathrm{tot}}\!:\!\delta\mF - \mB\cdot\delta\mH$. In \cref{sec:adjoint}, the sensitivity formulation calculates the derivatives of the homogenised responses in \cref{eq:homogenised-outputs} with respect to the prescribed macroscopic deformation gradient and referential magnetic field.

\section{Nonlinear forward solution}
\label{sec:forward}

\subsection{Coupled discrete residual and block structure}
\label{sec:forward:residual}

The solution at each prescribed macroscopic loading state $(\Fbar, \Hbar)$ is described by the nodal displacement vector $\uvec$ and magnetic-potential vector $\phivec$. The coupled state vector and assembled residual are expressed as
\begin{equation}
\label{eq:coupled-residual}
\bm{q}
\;=\;
\begin{bmatrix} \uvec \\ \phivec \end{bmatrix},
\qquad
\mR(\bm{q}; \Fbar, \Hbar)
\;=\;
\begin{bmatrix}
\mR_{\mathrm{mech}} \\
\mR_{\mathrm{mag}}
\end{bmatrix},
\end{equation}
where $\mR_{\mathrm{mech}}$ and $\mR_{\mathrm{mag}}$ are the discrete mechanical and magnetic-equilibrium residuals, respectively.

From the periodic decomposition of \cref{eq:pbc-split}, the equilibrium equations can be written in terms of the independent periodic degrees of freedom,
\begin{equation}
\label{eq:reduced-residual}
\mR_{r}(\bm{q}_{r}; \Fbar, \Hbar)
\;=\;
\bm{T}^{\mathsf T}
\mR\!\left(
\bm{T}\bm{q}_{r} + \bm{g};\,
\Fbar, \Hbar
\right)
\;=\;
\bm{0},
\end{equation}
where $\bm{T}$ reconstructs the full periodic nodal field from the independent variables $\bm{q}_{r}$, while $\bm{g}$ imposes the boundary jumps associated with the prescribed macroscopic loading. Multiplication by the transpose of $\bm{T}$ projects the full residual onto the independent degrees of freedom.

The magnetic and mechanical equations are coupled. The magnetic potential determines the local magnetic field, induction and Maxwell stress entering the mechanical equilibrium equations. In turn, the displacement affects the deformation-dependent transformations in the magnetic equations. The staggered solver handles these interactions sequentially. The accepted solution satisfies both equilibrium equations within the prescribed convergence tolerances.

During the Newton solve at a given load step, $\Fbar$ and $\Hbar$ remain fixed. The residual is differentiated with respect to the microscopic state, and the Jacobian for the full set of nodal variables is
\begin{equation}
\label{eq:block-K}
\mK
\;=\;
\left.
\frac{\partial\mR}{\partial\bm{q}}
\right|_{\Fbar, \Hbar}
\;=\;
\begin{bmatrix} \Kuu & \Kuphi \\ \Kphiu & \Kphiphi \end{bmatrix}.
\end{equation}
The diagonal blocks represent the mechanical and magnetic subproblems. The block $\Kuphi$ describes the influence of the magnetic state on mechanical equilibrium, while $\Kphiu$ describes the influence of deformation on magnetic equilibrium.

The periodic constraints make some nodal degrees of freedom dependent on others. An admissible correction can therefore be written as $\delta\bm{q} = \bm{T}\delta\bm{q}_{r}$, where $\delta\bm{q}_{r}$ contains the corrections to the independent degrees of freedom. The Jacobian acting on these independent degrees of freedom becomes
\begin{equation}
\label{eq:reduced-K}
\mK_{r}
\;=\;
\bm{T}^{\mathsf T}\mK\bm{T}.
\end{equation}
This reduction accounts for the periodic constraints while retaining all mechanical, magnetic and coupling contributions. The resulting block structure forms the basis of the staggered solution scheme described below.

\subsection{Staggered mechanical--magnetic solution algorithm}
\label{sec:forward:staggered}

\begin{figure}[tbp]
\centering
\includegraphics[width=\linewidth]{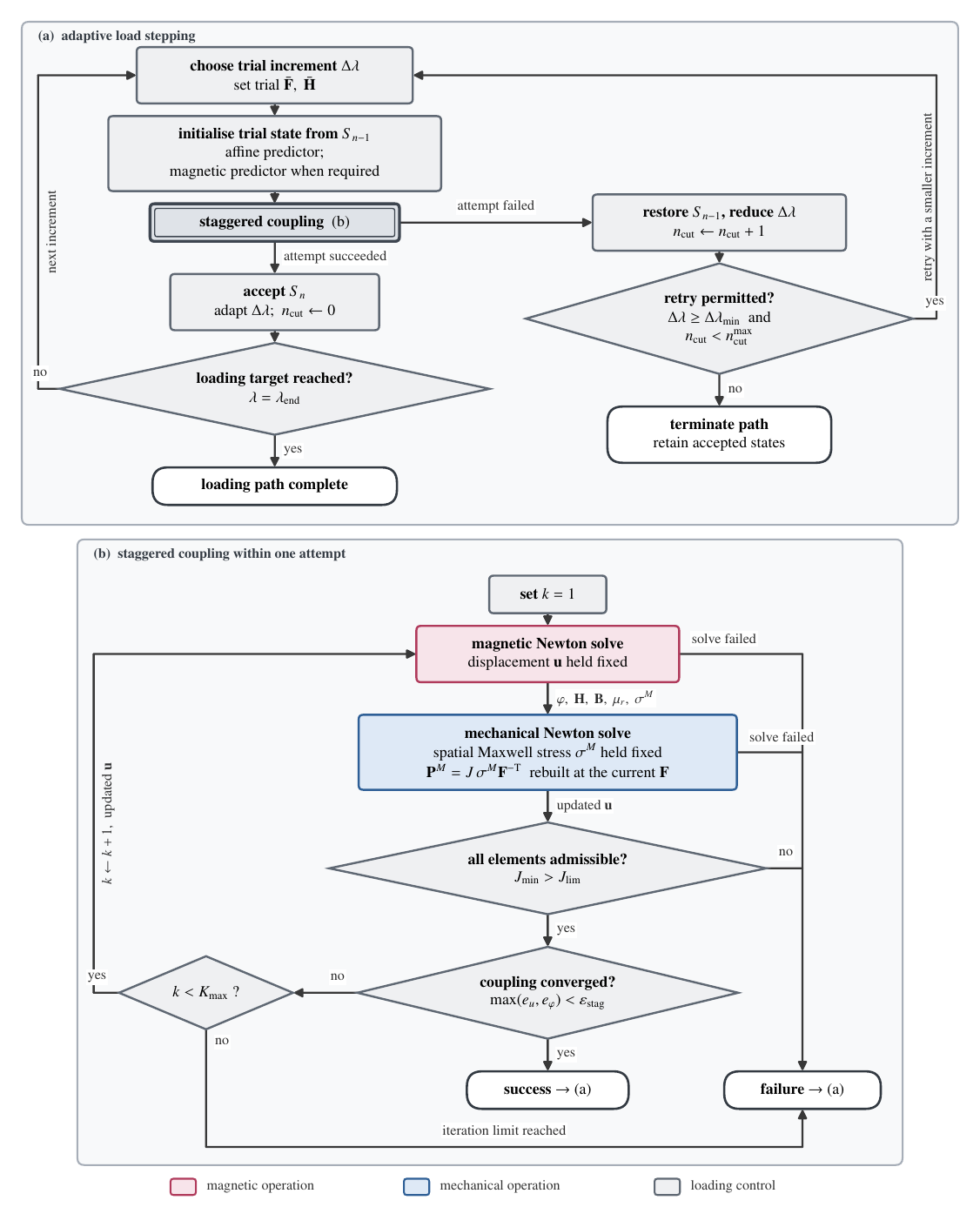}
\caption{Staggered forward-solution algorithm with adaptive load-step control. (a)~Adaptive load stepping: each increment starts from the last accepted state $S_{n-1}$, using an affine displacement predictor and, when the deformation changes under a non-zero applied field, an additional magnetic predictor. (b)~The staggered magnetic--mechanical exchange within a single attempt. The retry rule, its stopping limits and the counter $n_{\mathrm{cut}}$ are defined in \cref{app:forward:loadstep}.}
\label{fig:forward-alg}
\end{figure}

An overview of the solution process for one adaptive load step is shown in \cref{fig:forward-alg}. To progress from the last accepted state $S_{n-1}$ towards the prescribed macroscopic target $(\Fbar_{n}, \Hbar_{n})$, an affine displacement predictor generates a kinematically admissible displacement field and the corresponding predicted geometry. If the macroscopic deformation changes under a nonzero applied magnetic field, a complete preliminary magnetic solve is performed on this geometry. This provides initial guesses for the magnetic potential and permeability for the first magnetic solve of the staggered scheme. The associated magnetic fields and Maxwell stress define the predicted magnetic state. This prediction is used only for initialisation and does not replace the magnetic solve within the staggered cycle.

After initialisation, the outer iteration begins with a magnetic solve at fixed displacement. This provides the updated magnetic potential, magnetic field, induction, permeability and spatial Maxwell stress. A mechanical solve is then performed at fixed magnetic state to update the displacement. During the mechanical Newton iterations, the spatial Maxwell stress from the preceding magnetic solve remains constant, while its referential form is reconstructed consistently at the current displacement iterate (see \cref{sec:forward:maxwell}). The updated displacement is then passed back to the magnetic problem for the next cycle.

After each magnetic--mechanical cycle, the solver checks whether both subproblems have converged, whether the elements satisfy the minimum-Jacobian condition, and whether the displacement and magnetic-potential updates have converged. If all criteria are met, the solution is accepted as $S_{n}$. If further staggered iterations are needed, the solver repeats the cycle using the latest displacement and magnetic solution, up to the prescribed outer iteration limit.

In case of failure of either subproblem, inadmissible elements, or the maximum number of outer iterations being reached without convergence, the current load-step attempt is rejected. The last accepted solution $S_{n-1}$ is restored, the load increment reduced, and the same target attempted again. If a solution is successfully accepted, the solver proceeds from $S_{n}$ towards the next macroscopic target. The convergence criteria can be found in \cref{sec:forward:convergence}. The adaptive load-step control can be found in \cref{app:forward:loadstep}. The treatment of the Maxwell contribution is described in \cref{sec:forward:maxwell}.

\subsection{Convergence criteria}
\label{sec:forward:convergence}

Convergence criteria are applied to the magnetic and mechanical Newton iterations and the outer coupling loop. Newton convergence is assessed using the normalised residuals $r_{\mathrm{mag}}$ and $r_{\mathrm{mech}}$, calculated by dividing the current residual norm by the initial residual norm. For the mechanical Newton loop, the estimated remaining displacement correction ($e_{\mathrm{rem}}$) must also satisfy its convergence tolerance. Coupling convergence is assessed using the relative changes in displacement ($e_{u}$) and magnetic potential ($e_{\varphi}$) between two consecutive magnetic--mechanical cycles. Both must be below the tolerance $\varepsilon_{\mathrm{stag}}$, which is set to $10^{-3}$ for production runs unless otherwise specified. This value affects the finite-difference verification, as discussed further in \cref{sec:verification:tolerance}. Element admissibility requires the minimum deformation Jacobian ($J_{\min}$) to be greater than $J_{\lim}$. The tolerances are listed in \cref{tab:forward-convergence}. Full definitions of the convergence measures, together with details of the line search and adaptive load-step control, are provided in \cref{app:forward}.

\begin{table}[tbp]
\centering
\caption{Primary convergence and element-admissibility criteria used by the forward solver.}
\label{tab:forward-convergence}
\begin{tabular}{@{}ll@{}}
\toprule
Solver level & Acceptance criterion \\
\midrule
Magnetic Newton solve & $r_{\mathrm{mag}} < 10^{-5}$ \\
\addlinespace[2pt]
Mechanical Newton solve & $r_{\mathrm{mech}} < 10^{-3}$ \ and \ $e_{\mathrm{rem}} < 10^{-7}$ \\
\addlinespace[2pt]
Staggered coupling & $\max(e_{u}, e_{\varphi}) < \varepsilon_{\mathrm{stag}} = 10^{-3}$ \\
\addlinespace[2pt]
Element admissibility & $J_{\min} > J_{\lim} = 0.02$ \\
\bottomrule
\end{tabular}
\end{table}

\subsection{Maxwell-stress contribution in the mechanical solve}
\label{sec:forward:maxwell}

At each staggered cycle $k$, the magnetic problem is solved on the geometry defined by the current displacement. In the first cycle, this is the displacement from the affine displacement predictor described in \cref{sec:forward:staggered}. The magnetic solve gives the magnetic potential, field, induction, permeability and Maxwell--Cauchy stress $\bm{\sigma}^{M,k}$. The magnetic quantities are then held fixed while the mechanical solver updates the displacement.

While the spatial Maxwell--Cauchy stress is held fixed during the mechanical Newton solve, its first Piola--Kirchhoff form is not. At each displacement iteration $i$, this referential form is recalculated
\begin{equation}
\label{eq:maxwell-live}
\mP^{M,(i)}
=
J^{(i)}\,\bm{\sigma}^{M,k}\,\mF^{(i)-\mathsf T},
\qquad
\mP^{\mathrm{tot},(i)}
=
\mP^{\mathrm{mech},(i)} + \mP^{M,(i)}.
\end{equation}
This converts the spatial Maxwell--Cauchy stress into a referential stress for use in the mechanical equilibrium equation. Recalculating the deformation-dependent factors allows the referential Maxwell stress to reflect the changing deformation, while the spatial Maxwell--Cauchy stress remains fixed.

The mechanical tangent must account for this deformation dependence. With the spatial Maxwell--Cauchy stress held fixed, the variation of the Maxwell contribution is
\begin{equation}
\label{eq:maxwell-tangent}
\delta\mP^{M}\big|_{\bm{\sigma}^{M}}
=
\delta J\,\bm{\sigma}^{M}\mF^{-\mathsf T}
+
J\,\bm{\sigma}^{M}\,\delta\mF^{-\mathsf T},
\end{equation}
where
\begin{equation}
\label{eq:maxwell-kinematic}
\delta J = J\,\mF^{-\mathsf T}\!:\delta\mF,
\qquad
\delta\mF^{-\mathsf T} = -\mF^{-\mathsf T}\delta\mF^{\mathsf T}\mF^{-\mathsf T},
\qquad
\delta\mF = \nabla_{X}\delta\uvec .
\end{equation}
The first term represents the contribution from the change in the local volume ratio, and the second represents the contribution from the change in the mapping between the spatial and reference configurations.

The mechanical residual can be split into its mechanical and Maxwell contributions
\begin{equation}
\label{eq:mech-residual-split}
\mR_{u}
=
\mR_{u}^{\mathrm{mech}} + \mR_{u}^{M}.
\end{equation}
The Maxwell contribution $\mR_{u}^{M}$ represents the part of the current mechanical force imbalance due to the Maxwell stress. Newton's method also requires the corresponding tangent
\begin{equation}
\label{eq:maxwell-Kuu}
\Kuu
=
\Kuu^{\mathrm{mech}} + \Kuu^{M},
\qquad
\Kuu^{M}
=
\left.
\frac{\partial\mR_{u}^{M}}{\partial\uvec}
\right|_{\bm{\sigma}^{M,k}}.
\end{equation}
This residual contribution and its tangent describe the same Maxwell contribution. The residual term takes into account the Maxwell contribution at the current displacement, while the tangent term describes its variation with displacement. This ensures that the tangent used in Newton's method is consistent with the Maxwell stress in the residual.

Once mechanical convergence has been achieved, the displacement field is passed back to the magnetic solver. The magnetic variables and Maxwell--Cauchy stress are recalculated on the updated geometry. When the staggered solve has converged, the magnetic and mechanical solutions are consistent within the prescribed tolerance. The accepted Maxwell stress therefore corresponds to the accepted coupled state within that tolerance.

\subsection{Numerical implementation}
\label{sec:forward:cost}

The finite-element framework was implemented in Python, with the periodic constraints applied through the reduction described in \cref{sec:forward:residual}. Both subproblems are assembled as sparse systems. The reduced mechanical Newton systems are solved using PARDISO through the \texttt{pypardiso} interface~\citep{Pardiso2004}, while the smaller magnetic-potential systems are solved using SciPy's sparse direct solver. The consistent mechanical tangent, including the material and deformation-dependent Maxwell contributions, is assembled at each Newton iteration. Its factorisation is reused when evaluating the remaining-correction estimate defined in \cref{app:forward:convergence}.

The element calculations are compiled with Numba~\citep{Lam2015}. Residual and tangent are assembled together at the Newton iterates, whereas line-search trials use a residual-only kernel preceded by a compiled scan of the minimum element Jacobian, which enforces the admissibility condition before the trial residual is formed. This avoids assembling the tangent for trial updates that are not accepted.

\section{Fully coupled magneto-mechanical sensitivity method}
\label{sec:adjoint}

\subsection{Definition of the macroscopic sensitivity problem}
\label{sec:adjoint:problem}

The macroscopic loading comprises two normal deformation components and one in-plane simple-shear component, represented by the upper-triangular deformation gradient
\begin{equation}
\label{eq:Fbar-family}
\Fbar =
\begin{bmatrix}
\bar{F}_{11} & \bar{F}_{12} \\
0          & \bar{F}_{22}
\end{bmatrix},
\end{equation}
together with the two applied macroscopic magnetic-field components. The input and output vectors are defined as
\begin{equation}
\label{eq:theta-J-vectors}
\boldsymbol\theta =
[\bar{H}_{1},\bar{H}_{2},\bar{F}_{11},\bar{F}_{22},\bar{F}_{12}]^{\mathsf T},
\qquad
\bar{\mathbf J} =
[\bar{P}_{11},\bar{P}_{22},\bar{P}_{12},\bar{B}_{1},\bar{B}_{2}]^{\mathsf T}.
\end{equation}
Here, $\bar{P}_{ij}$ are components of the homogenised first Piola--Kirchhoff stress conjugate to the deformation coordinates defined above, and $\bar{B}_{i}$ are components of the homogenised magnetic induction. The resulting constitutive Jacobian, equivalently termed the macroscopic sensitivity matrix,
\begin{equation}
\mathbf S =
\frac{d\bar{\mathbf J}}{d\boldsymbol\theta}
\in \mathbb R^{5\times5},
\end{equation}
contains $25$ entries and is evaluated at the converged microstructural state $(\uvec^{\star},\phivec^{\star})$ satisfying the coupled residual equations for the prescribed macroscopic loading $(\Fbar,\Hbar)$. The input and output ordering defined above is used throughout the paper. To maintain consistency with the notation used in the implementation and archived data, the two components of the prescribed referential magnetic field are written as $H_{0x}\equiv\bar{H}_{1}$ and $H_{0y}\equiv\bar{H}_{2}$ wherever those results are reported. Geometry descriptors (particle volume fraction, particle radius, individual particle positions) are excluded from the input set: under the discrete phase-assignment parameterisation used here their derivatives are not defined, because moving a particle--matrix interface across the fixed element mesh changes the phase assignment discontinuously. Parameterisations that do define them --- shape-derivative, fitted-mesh, level-set, immersed or density-based --- are deferred to future work.

\subsection{Sensitivity computation and verification strategy}
\label{sec:adjoint:directvsadjoint}

The sensitivity matrix can be computed from the linearised coupled equations using direct or adjoint differentiation~\citep{Michaleris1994}. Direct differentiation follows the response to one input and constructs the matrix column by column, requiring one linear solve per input. Adjoint differentiation works from one output through the transposed system and constructs the matrix row by row, requiring one solve per output. At a converged state, both formulations produce the same sensitivity matrix up to linear-solver tolerances.

The present problem has five inputs and five outputs, so the two methods have comparable costs. The adjoint is adopted as the principal formulation; if the input space is later extended to material parameters, its number of solves will remain determined by the number of outputs. Direct differentiation is retained as an algebraic cross-check. As both methods use the same derivative operators, their agreement verifies the implementation but does not constitute independent numerical validation.

Finite differences provide a complementary end-to-end check by perturbing each input and re-solving the nonlinear forward problem. Their need for repeated nonlinear solutions, together with their sensitivity to perturbation error and solver noise, limits their role to numerical verification in \cref{sec:verification}.

\subsection{Direct sensitivity formulation}
\label{sec:adjoint:direct}

At the converged RVE solution, the nodal displacement vector $\uvec$ and magnetic scalar-potential vector $\phivec$ are combined into the discrete state vector
\begin{equation}
\label{eq:coupled-state-vector}
\bm{q}
=
\begin{bmatrix}
\uvec\\
\phivec
\end{bmatrix}.
\end{equation}
The direct method determines how this state changes in response to each macroscopic input. It uses the global coupled Jacobian $\mK=\partial\mR/\partial\bm{q}$ defined in \cref{eq:block-K}, including the derivatives that transmit changes between the mechanical and magnetic fields. The element-level construction and global assembly of this Jacobian are detailed in \cref{sec:adjoint:element}.

With the reduced Jacobian $\mK_{r}$ of \cref{eq:reduced-K}, the direct sensitivity equation for each macroscopic input $\theta_i$ reads
\begin{equation}
\label{eq:direct-reduced-system}
\mK_{r}
\frac{\partial\bm{q}_{r}}{\partial\theta_i}
=
-
\bm{T}^{\mathsf T}\mK
\frac{\partial\bm{g}}{\partial\theta_i}.
\end{equation}
The right-hand side is the residual variation induced by the change in the prescribed macroscopic boundary conditions. Solving \cref{eq:direct-reduced-system} gives the response of the independent degrees of freedom required to maintain equilibrium.

The complete state sensitivity is reconstructed as
\begin{equation}
\label{eq:direct-state-sensitivity}
\frac{\partial\bm{q}}{\partial\theta_i}
=
\bm{T}
\frac{\partial\bm{q}_{r}}{\partial\theta_i}
+
\frac{\partial\bm{g}}{\partial\theta_i}
=
\begin{bmatrix}
\displaystyle\frac{\partial\uvec}{\partial\theta_i}\\[6pt]
\displaystyle\frac{\partial\phivec}{\partial\theta_i}
\end{bmatrix}.
\end{equation}
The corresponding constitutive sensitivity follows from
\begin{equation}
\label{eq:direct-output-sensitivity}
\frac{d\bar{\mathbf J}}{d\theta_i}
=
\frac{\partial\bar{\mathbf J}}{\partial\bm{q}}
\frac{\partial\bm{q}}{\partial\theta_i}
=
\frac{\partial\bar{\mathbf J}}{\partial\uvec}
\frac{\partial\uvec}{\partial\theta_i}
+
\frac{\partial\bar{\mathbf J}}{\partial\phivec}
\frac{\partial\phivec}{\partial\theta_i}.
\end{equation}
The output derivatives are evaluated at the converged state by differentiating the volume-average definitions in \cref{eq:homogenised-outputs}; their construction is described in \cref{sec:adjoint:rhs}. Each vector $d\bar{\mathbf J}/d\theta_i$ forms one column of the sensitivity matrix. Repeating the calculation for the five inputs produces the complete $5\times5$ direct result used to cross-check the adjoint formulation.

\subsection{Adjoint sensitivity formulation}
\label{sec:adjoint:formulation}

The adjoint formulation rearranges the direct sensitivity equations so that the state sensitivity does not need to be solved separately for every input. Consider one scalar homogenised output
\begin{equation}
\label{eq:scalar-output-set}
J
\in
\left\{
\bar{P}_{11},
\bar{P}_{22},
\bar{P}_{12},
\bar{B}_{1},
\bar{B}_{2}
\right\}.
\end{equation}
The derivative $\partial J/\partial\bm{q}$ describes how this output changes with the displacement and magnetic-potential degrees of freedom. For the selected output, the adjoint variable $\boldsymbol\lambda$ is obtained from
\begin{equation}
\label{eq:reduced-adjoint-formulation}
\mK_{r}^{\mathsf T}\boldsymbol\lambda
=
\bm{T}^{\mathsf T}
\left(
\frac{\partial J}{\partial\bm{q}}
\right)^{\mathsf T}.
\end{equation}
This is the transpose of the same reduced coupled system used by the direct method. Its right-hand side transfers the derivative of the selected output to the independent degrees of freedom.

Once $\boldsymbol\lambda$ has been calculated, the sensitivity of $J$ to any macroscopic input $\theta_i$ follows from
\begin{equation}
\label{eq:adjoint-output-sensitivity}
\frac{dJ}{d\theta_i}
=
\frac{\partial J}{\partial\bm{q}}
\frac{\partial\bm{g}}{\partial\theta_i}
-
\boldsymbol\lambda^{\mathsf T}
\bm{T}^{\mathsf T}\mK
\frac{\partial\bm{g}}{\partial\theta_i}.
\end{equation}
The first term is the output change associated directly with the prescribed boundary variation. The second accounts for the accompanying equilibrium response of the internal displacement and magnetic-potential fields. Because $\bm{g}$ is purely magnetic for the two field inputs and purely mechanical for the three deformation inputs, the first term reduces to a single non-zero block for each input; omitting it changes the deformation-input sensitivities by orders of magnitude and is not an admissible simplification. The adjoint method therefore gives the sensitivity of the selected output to all five inputs without explicitly calculating $\partial\bm{q}/\partial\theta_i$ for each input.

One adjoint solve produces one row of the sensitivity matrix. Repeating the calculation for the five homogenised outputs gives the complete $5\times5$ matrix. The coupled Jacobian, output derivatives, and numerical solution of the adjoint system are described in \cref{sec:adjoint:element,sec:adjoint:rhs,sec:adjoint:solver}.

\subsection{Element-level construction and assembly of the coupled tangent matrix}
\label{sec:adjoint:element}

The direct and adjoint formulations require the tangent matrix
\begin{equation}
\label{eq:coupled-tangent-def}
\mK
=
\frac{\partial \mR}{\partial \bm{q}},
\end{equation}
which describes how the coupled mechanical and magnetic residuals change with the nodal displacement and magnetic-potential degrees of freedom. Although the nonlinear equilibrium problem is solved sequentially, sensitivity analysis requires the complete coupled tangent, including the interaction between the two fields. It is therefore reconstructed at the converged RVE state from the combined element residual.

For a four-node quadrilateral element, the local state and residual vectors are written as
\begin{equation}
\label{eq:elem-residual}
\bm{q}_{\mathrm{el}}
=
\begin{bmatrix}
\uvec_{\mathrm{el}}\\
\phivec_{\mathrm{el}}
\end{bmatrix}
\in\mathbb{R}^{12},
\qquad
\mR_{\mathrm{el}}
=
\begin{bmatrix}
\mR_{\mathrm{mech}}^{\mathrm{el}}\\
\mR_{\mathrm{mag}}^{\mathrm{el}}
\end{bmatrix}
\in\mathbb{R}^{12}.
\end{equation}
where $\uvec_{\mathrm{el}}\in\mathbb{R}^{8}$ contains the displacement degrees of freedom and $\phivec_{\mathrm{el}}\in\mathbb{R}^{4}$ contains the magnetic scalar-potential degrees of freedom. Differentiating the combined residual with respect to the element state gives
\begin{equation}
\label{eq:elem-block-decomp}
\mK_{\mathrm{el}}
=
\frac{\partial\mR_{\mathrm{el}}}
{\partial\bm{q}_{\mathrm{el}}}
=
\begin{bmatrix}
\Kuu^{\mathrm{el}} & \Kuphi^{\mathrm{el}}\\
\Kphiu^{\mathrm{el}} & \Kphiphi^{\mathrm{el}}
\end{bmatrix}.
\end{equation}
The diagonal blocks describe the mechanical and magnetic responses within their respective fields, whereas the off-diagonal blocks describe the coupling between displacement and magnetic potential. The element tangent is evaluated by central differences at the converged state. Each perturbation reevaluates both components of the element residual, ensuring that the coupled response is retained. The displacement and magnetic-potential perturbations, $10^{-10}$ and $10^{-4}$, were selected from a convergence sweep of the assembled element blocks. This local differentiation does not require the nonlinear RVE problem to be solved again.

The block $\Kuu$ defined here is the displacement derivative of the complete coupled residual at fixed magnetic potential. It is therefore distinct from the staggered mechanical solver tangent of \cref{sec:forward:maxwell}, which holds the Maxwell--Cauchy stress from the preceding magnetic solve fixed.

\begin{figure}[tbp]
\centering
\includegraphics[width=0.817\linewidth]{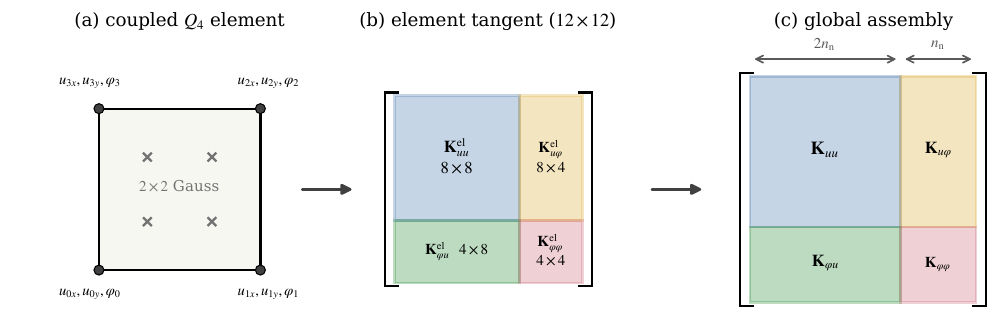}
\caption{Construction of the coupled tangent matrix from element to global level: (a)~coupled element, (b)~element tangent blocks, and (c)~global assembly.}
\label{fig:element-assembly}
\end{figure}

As illustrated in \cref{fig:element-assembly}, the coupled degrees of freedom are first collected at the element level, the four tangent blocks are then evaluated, and the resulting element matrices are assembled into the corresponding blocks of the global sparse tangent matrix. The reduced matrix $\mK_{r}=\bm{T}^{\mathsf T}\mK\bm{T}$ is subsequently used in the direct and adjoint systems.

\subsection{Adjoint right-hand sides and parameter derivatives}
\label{sec:adjoint:rhs}

For each output $J\in\{\bar{P}_{11},\bar{P}_{22},\bar{P}_{12},\bar{B}_{1},\bar{B}_{2}\}$, the adjoint right-hand side requires the state derivatives
\begin{equation}
\label{eq:rhs-du-dphi}
\frac{\partial J}{\partial\uvec},
\qquad
\frac{\partial J}{\partial\phivec},
\end{equation}
evaluated at the converged RVE state. Collectively, these derivatives form four operator blocks,
\begin{equation}
\label{eq:output-operator-blocks}
\frac{\partial\bar{\mathbf J}}{\partial\bm{q}}
=
\begin{bmatrix}
\dfrac{\partial\Pbar}{\partial\uvec} &
\dfrac{\partial\Pbar}{\partial\phivec} \\[8pt]
\dfrac{\partial\Bbar}{\partial\uvec} &
\dfrac{\partial\Bbar}{\partial\phivec}
\end{bmatrix}.
\end{equation}

All four blocks are evaluated by central differences of the same element functionals used to assemble the homogenised outputs. For each element, one displacement or magnetic-potential degree of freedom is perturbed in both directions while the other state variable is held fixed. The element output is reevaluated and its derivative is accumulated into the corresponding global vector.

For $\partial\Pbar/\partial\uvec$, reevaluating the stress functional includes both the mechanical stress and the complete deformation dependence of the Maxwell stress. The cross-derivative $\partial\Pbar/\partial\phivec$ captures the magnetic dependence of the Maxwell contribution. Similarly, $\partial\Bbar/\partial\uvec$ includes the deformation dependence of the referential induction, while $\partial\Bbar/\partial\phivec$ reevaluates the nonlinear permeability at the perturbed magnetic-field magnitude. In all four blocks the relative permeability is reinterpolated at the perturbed field magnitude rather than held at its converged value. Because no derivative is written out in closed form, no contribution present in a functional can be absent from its derivative.

The perturbation size for each operator is selected from its own convergence sweep. The production values are $10^{-10}$ for $\partial\Pbar/\partial\uvec$, $10^{-11}$ for $\partial\Bbar/\partial\uvec$, and $10^{-5}$ for both magnetic-potential derivatives. The same values are used at every loading state.

This local differentiation is distinct from the end-to-end finite differences used in \cref{sec:verification}. The converged RVE state is held fixed, and only the element output functionals are reevaluated; no additional nonlinear equilibrium solution is required.

The macroscopic inputs enter the discrete system through the affine boundary vector of \cref{eq:pbc-split},
\begin{equation}
\label{eq:g-split}
\bm{g}
=
\begin{bmatrix}
\bm{g}_{u} \\
\bm{g}_{\varphi}
\end{bmatrix}.
\end{equation}
A deformation input modifies only $\bm{g}_{u}$, whereas a magnetic-field input modifies only $\bm{g}_{\varphi}$. Defining
\begin{equation}
\label{eq:g-derivatives}
\bm{G}_{u,IJ}
=
\frac{\partial\bm{g}_{u}}{\partial\bar{F}_{IJ}},
\qquad
\bm{G}_{\varphi,j}
=
\frac{\partial\bm{g}_{\varphi}}{\partial\bar{H}_{j}},
\end{equation}
multiplication by the complete coupled tangent produces contributions to both equilibrium equations,
\begin{equation}
\label{eq:cross-params}
\frac{\partial\mR}{\partial\bar{F}_{IJ}}
=
\begin{bmatrix}
\Kuu\,\bm{G}_{u,IJ} \\
\Kphiu\,\bm{G}_{u,IJ}
\end{bmatrix},
\qquad
\frac{\partial\mR}{\partial\bar{H}_{j}}
=
\begin{bmatrix}
\Kuphi\,\bm{G}_{\varphi,j} \\
\Kphiphi\,\bm{G}_{\varphi,j}
\end{bmatrix}.
\end{equation}
Thus, a prescribed deformation also changes the magnetic residual through $\Kphiu$, while a prescribed magnetic field changes the mechanical residual through $\Kuphi$. Premultiplication by $\bm{T}^{\mathsf T}$ gives the reduced right-hand side used in the direct and adjoint equations of \cref{sec:adjoint:direct,sec:adjoint:formulation}.

\subsection{Solution of the transposed coupled system}
\label{sec:adjoint:solver}

After the periodic reduction, each output requires one solution $\bm{\lambda}_{J}$ of the transposed system in \cref{eq:reduced-adjoint-formulation}, with right-hand side $\bm{b}_{J}=\bm{T}^{\mathsf T}(\partial J/\partial\bm{q})^{\mathsf T}$. The reduced tangent $\mK_{r}$ is fixed at each converged loading state, whereas the right-hand side changes with the selected output. Because the mechanical and magnetic equations have substantially different numerical scales, the reduced operator is first block-equilibrated, with one scaling factor applied to all mechanical and another to all magnetic-potential unknowns. The equilibrated matrix is factorised once per converged loading state using the SuperLU sparse direct solver~\citep{Li2005}. The transposed factors then give each of the five adjoint solutions by two triangular substitutions, while the factors without transposition serve the forward-mode direct sensitivity systems, so one factorisation serves both differentiation methods. The equilibration, factorisation and solution steps are given in \cref{app:solver} and illustrated in \cref{fig:adjoint-arch}.

Although sparse LU requires neither an iterative convergence process nor a preconditioner, each solution is verified against the original, unscaled adjoint system through the residual $\bm{r}_{J}=\bm{b}_{J}-\mK_{r}^{\mathsf T}\bm{\lambda}_{J}$.
The relative residuals of the mechanical and magnetic equations are evaluated separately using
\begin{equation}
\label{eq:rbs}
r_{\mathrm{bs}}
=
\max
\left(
\frac{\lVert\bm{r}_{J,u}\rVert}
     {\lVert\bm{b}_{J,u}\rVert},
\frac{\lVert\bm{r}_{J,\varphi}\rVert}
     {\lVert\bm{b}_{J,\varphi}\rVert}
\right)
\leq 10^{-5}.
\end{equation}
Here, $r_{\mathrm{bs}}$ is the block-scaled residual. Checking the two blocks separately prevents the larger mechanical equations from concealing an unresolved magnetic contribution. The value $10^{-5}$ is a conservative acceptance threshold for the linear-system solution rather than an iterative solver tolerance. This check verifies that the assembled adjoint equation has been solved accurately; the accuracy of the assembled sensitivity operators is assessed independently in \cref{sec:verification}.

\section{Verification and numerical assessment}
\label{sec:verification}

This section evaluates the numerical reliability of the forward and sensitivity calculations. The RVE size is first selected by comparing the response statistics of multiple independently generated microstructures, after which the forward solver is verified against COMSOL Multiphysics. The sensitivity assessment then proceeds in two stages: the direct and adjoint routes are compared as an algebraic consistency check, and the complete tangent is compared entry by entry with four-level finite differences at representative magneto-mechanical loading states. The section closes by assessing the computational cost of the sensitivity methods and the solver accuracy each requires.

\subsection{Verification cases and operating points}
\label{sec:verification:setup}

The fixed reference microstructure introduced in \cref{sec:rve} serves as the canonical RVE throughout the verification programme. It has a nominal particle volume fraction of $10\,\%$, a particle radius of $r_{p} = \SI{5}{\micro\metre}$, and a fixed particle arrangement. Its adopted cell size is established by the statistical study in \cref{sec:verification:rvesize}. The same RVE is subsequently used for the forward-solver, sensitivity, and computational-cost assessments. Forward verification against COMSOL Multiphysics~6.2~\citep{COMSOL} considers four representative load cases: pure mechanical tension, pure magnetic loading, coupled magnetic tension, and coupled magnetic simple shear.

The complete sensitivity matrix is assessed at the five magneto-mechanical loading states listed in \cref{tab:statedef}. All five share the same tensile deformation,
\begin{equation}
\label{eq:common-deformation}
\bar{F}_{11} = 0.8187, \qquad \bar{F}_{22} = 1.2214,
\end{equation}
and differ only in the applied magnetic field and the superposed simple shear.

The states progress from the simplest configuration to the most strongly coupled. State S1 applies a field aligned with the $x_{1}$ axis, and therefore perpendicular to the tensile direction $x_{2}$, with no shear. S2a rotates the field to $45^{\circ}$, while S2b retains the aligned field and superposes a simple shear $\bar{F}_{12} = 0.20$. S2c combines the rotated field with that shear, and S3 repeats this combination at twice the field magnitude. The field strength $\mu_{0}|\Hbar| = \SI{0.25}{\tesla}$ used by the first four states corresponds to $|\Hbar| = \SI{199}{\kilo\ampere\per\metre}$. Together, the five states isolate the effects of field orientation, shear deformation, and field strength, and each of them undergoes the complete direct--adjoint comparison and four-level finite-difference assessment.

\begin{table}[!ht]
\centering
\caption{Loading states used in the sensitivity assessment. All states retain $\ln\bar{F}_{22} = 0.20$, while the magnetic-field magnitude, field orientation, and shear deformation vary as shown.}
\label{tab:statedef}
\begin{footnotesize}
\setlength{\tabcolsep}{4pt}
\begin{tabular}{@{}l >{\raggedright\arraybackslash}p{0.245\linewidth} c c c >{\raggedright\arraybackslash}p{0.272\linewidth}@{}}
\toprule
ID & Loading state & $\mu_{0}|\Hbar|$\,[T] & Field angle & $\gamma = \bar{F}_{12}$ & Role \\
\midrule
S1  & Aligned-field tension               & 0.25 & $0^{\circ}$  & 0    & baseline; aligned field, no shear \\
\addlinespace[2pt]
S2a & Rotated-field tension               & 0.25 & $45^{\circ}$ & 0    & field-orientation variation \\
\addlinespace[2pt]
S2b & Aligned-field tension--shear        & 0.25 & $0^{\circ}$  & 0.20 & shear variation \\
\addlinespace[2pt]
S2c & Rotated-field tension--shear        & 0.25 & $45^{\circ}$ & 0.20 & combined field rotation and shear \\
\addlinespace[2pt]
S3  & Strong rotated-field tension--shear & 0.50 & $45^{\circ}$ & 0.20 & field-magnitude extension \\
\bottomrule
\end{tabular}
\end{footnotesize}
\end{table}

\subsection{RVE-size selection and forward-solver verification}
\label{sec:verification:rvesize}
\label{sec:verification:comsol}

The cell-size study was deliberately performed using a particle diameter of $d = \SI{12}{\micro\metre}$ ($r_{p} = \SI{6}{\micro\metre}$) and a nominal particle volume fraction of $30\,\%$. The selected diameter represents the upper end of the particle-size range considered for the framework. At a fixed cell size and particle fraction, larger particles give a smaller $L/d$ ratio and fewer particles within the RVE, making the averaged response more sensitive to the particular particle arrangement. The high particle fraction additionally strengthens particle--particle magnetic interactions. Their combination therefore provides a demanding screening condition for selecting the cell size.

Four cell sizes, $L/d = \{5, 8, 10, 12\}$, were examined under purely magnetic loading up to $\mu_{0}|\bar{H}_{1}| = \SI{0.5}{\tesla}$, using 20 independently generated microstructures at each size. Demonstrating stable response statistics under this condition supports the use of the selected physical cell size for the smaller particles and lower particle fractions considered by the framework. This remains a conservative engineering selection rather than a formal guarantee for every possible particle distribution.

The ensemble-mean mechanical stress $\langle\bar{\sigma}_{11}^{\mathrm{mech}}\rangle_{s}$ was used to assess the effect of cell size. Taking the largest tested cell, $L/d = 12$, as the reference, the mean-path deviation was defined as
\begin{equation}
\label{eq:rve-path-deviation}
\Delta_{L} =
100\,
\frac{
\displaystyle
\max_{\bar{H}_{1}}
\left|
\left\langle\bar{\sigma}_{11}^{\mathrm{mech}}\right\rangle_{s,L}
-
\left\langle\bar{\sigma}_{11}^{\mathrm{mech}}\right\rangle_{s,L/d=12}
\right|
}{
\displaystyle
\max_{\bar{H}_{1}}
\left|
\left\langle\bar{\sigma}_{11}^{\mathrm{mech}}\right\rangle_{s,L/d=12}
\right|
}.
\end{equation}
Thus, $\Delta_{L}$ measures the largest difference between the mean stress curve for a given cell and that of the largest cell over the complete loading path, expressed as a percentage of the maximum reference stress. The value for $L/d = 12$ is zero by definition because this size provides the reference curve.

\begin{figure}[tbp]
\centering
\includegraphics[width=0.792\linewidth]{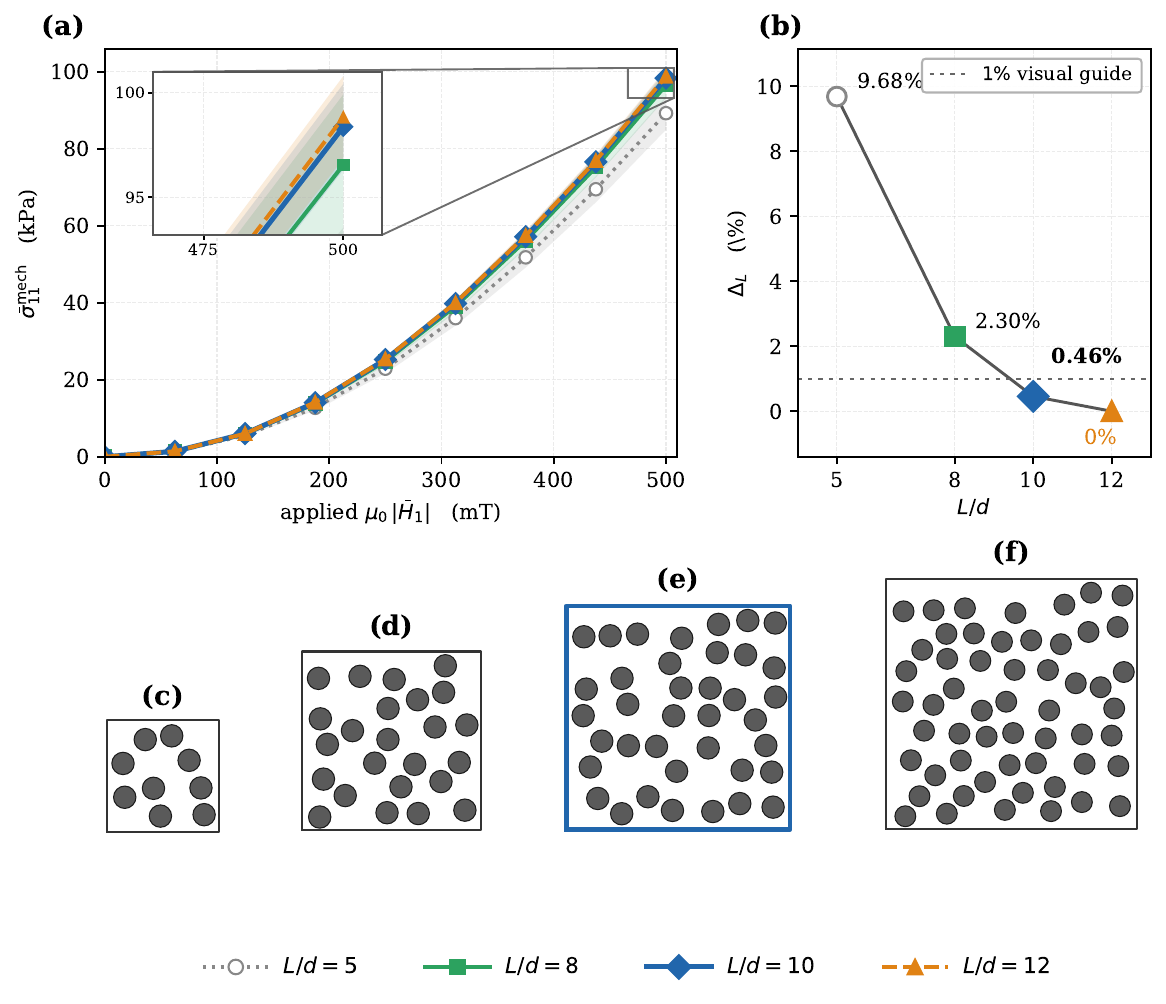}
\caption{RVE-size study under purely magnetic loading (particle volume fraction $\mathrm{VF} = 30\,\%$, $r_{p} = \SI{6}{\micro\metre}$; 20 realisations per size). (a)~Ensemble-mean stress with $\pm 1$ standard deviation. (b)~Mean-path deviation from the $L/d = 12$ reference; the dashed line denotes the $1\,\%$ selection tolerance. (c--f)~Representative microstructures; the blue frame marks the selected $L/d = 10$ cell.}
\label{fig:rve-size}
\end{figure}

\Cref{fig:rve-size}(a) presents the ensemble-mean responses and their realisation-to-realisation scatter, while \cref{fig:rve-size}(b) shows the corresponding values of $\Delta_{L}$. The $L/d = 8$ result remains above the adopted $1\,\%$ tolerance, whereas $L/d = 10$ gives a deviation of $0.46\,\%$ and an endpoint coefficient of variation close to that of $L/d = 12$ ($2.09\,\%$ and $2.00\,\%$, respectively). Therefore, $L/d = 10$, corresponding to $L = \SI{120}{\micro\metre}$, was selected as the first tested size with sufficiently stable response statistics and a suitable balance between representativeness and computational cost. Representative microstructures are shown in \cref{fig:rve-size}(c--f).

\begin{figure}[tbp]
\centering
\includegraphics[width=0.792\linewidth]{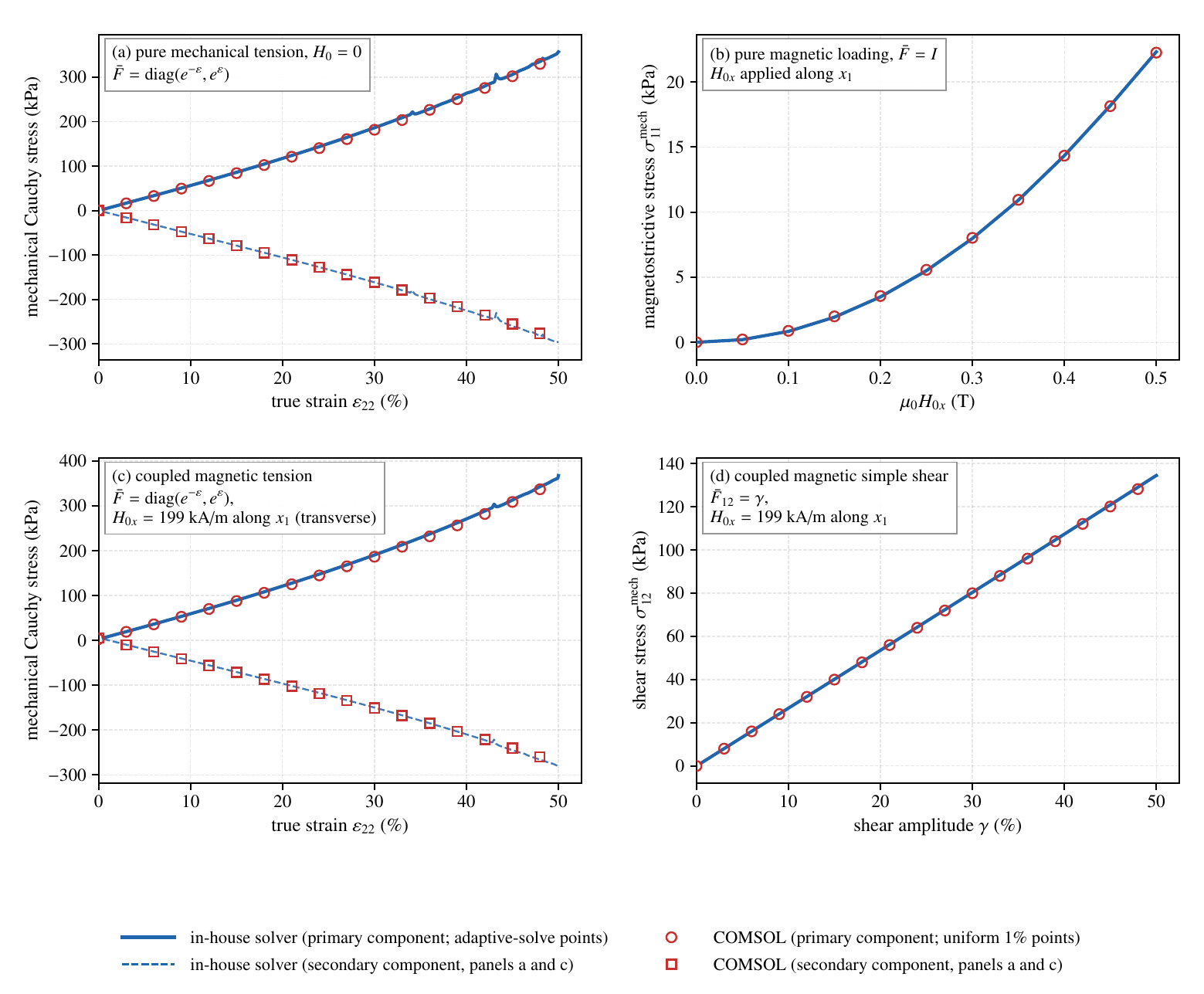}
\caption{Forward-response comparison with COMSOL Multiphysics~6.2 for the canonical RVE: (a)~mechanical tension, (b)~magnetic loading, (c)~coupled magnetic tension, and (d)~coupled magnetic simple shear. Lines denote the in-house solver and markers denote COMSOL.}
\label{fig:comsol}
\end{figure}

Using the selected cell size, the forward solver was compared with COMSOL Multiphysics~6.2~\citep{COMSOL} under the four loading paths shown in \cref{fig:comsol}. These cases examine purely mechanical and magnetic responses, followed by coupled magnetic tension and simple shear. As summarised in \cref{tab:comsol}, the median relative error remains at or below $2.2\,\%$ over all four paths.

\begin{table}[t]
\centering
\caption{Median per-step relative error of the in-house solver relative to COMSOL Multiphysics~6.2 for the canonical RVE.}
\label{tab:comsol}
\begin{footnotesize}
\setlength{\tabcolsep}{4pt}
\begin{tabular}{@{}llcc@{}}
\toprule
Load case & Component & Sweep range & Median \\
\midrule
(a) Mechanical tension        & $\sigma_{22}^{\rm mech}$ & $\ln\bar{F}_{22} = 0$--$0.50$           & $2.2\,\%$ \\
(b) Magnetic loading          & $\sigma_{11}^{\rm mech}$ & $\mu_{0}H_{0x} = 0$--$0.5\,$T         & $0.9\,\%$ \\
(c) Coupled magnetic tension  & $\sigma_{22}^{\rm mech}$ & $\ln\bar{F}_{22} = 0$--$0.50$           & $1.9\,\%$ \\
(d) Coupled magnetic shear    & $\sigma_{12}^{\rm mech}$ & $\gamma = 0$--$50\,\%$                & $0.5\,\%$ \\
\bottomrule
\end{tabular}
\end{footnotesize}
\end{table}

\begin{figure}[tbp]
\centering
\includegraphics[width=0.792\linewidth]{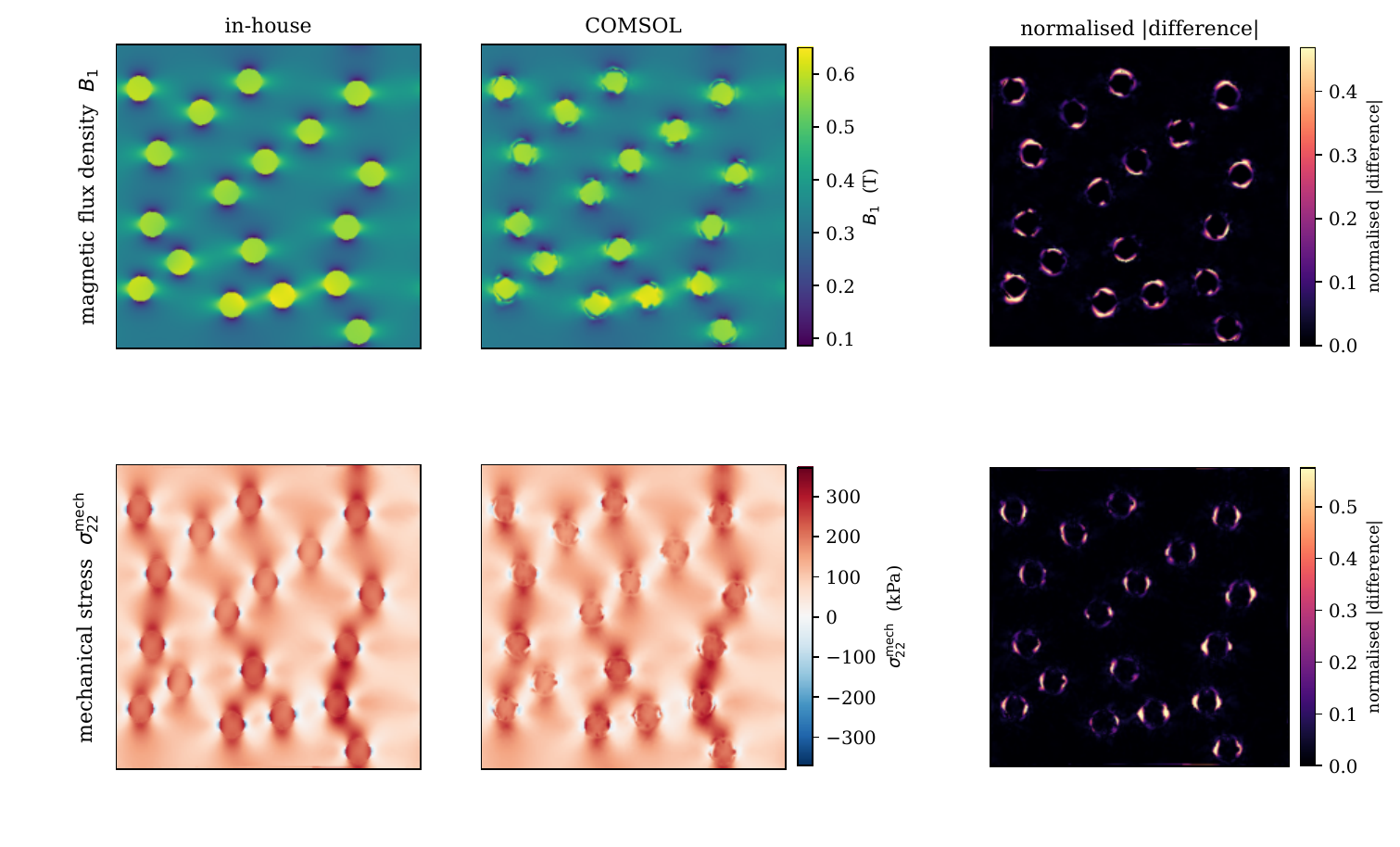}
\caption{Field-level comparison at a representative operating point, $\ln\bar{F}_{22} = 0.20$, on the coupled magnetic tension path of \cref{fig:comsol}(c). Rows show $B_{1}$ and $\bar{\sigma}_{22}^{\mathrm{mech}}$; columns show the in-house solution, COMSOL solution, and normalised absolute difference.}
\label{fig:field-forward}
\end{figure}

\Cref{fig:field-forward} further compares the spatial distributions of $B_{1}$ and $\bar{\sigma}_{22}^{\mathrm{mech}}$ at a representative operating point, $\ln\bar{F}_{22} = 0.20$, on the coupled magnetic tension path of \cref{fig:comsol}(c). Because these fields change abruptly across particle--matrix boundaries, a narrow region surrounding each interface was excluded to prevent interpolation effects from dominating the comparison. The resulting normalised $L_{2}$ errors are $2.0\,\%$ for $B_{1}$ and $3.7\,\%$ for $\bar{\sigma}_{22}^{\mathrm{mech}}$, supporting the agreement observed in the homogenised responses.

\subsection{Verification of the complete sensitivity matrix}
\label{sec:verification:5x5}
\label{sec:verification:goldstandard}
\label{sec:verification:combined}

The sensitivity formulation is assessed at each of the five loading states of \cref{tab:statedef}. The assessment proceeds in two stages that answer different questions. The direct and adjoint routes are first compared with each other, which cross-checks the adjoint-specific algebra but cannot test the derivative operators that the two routes share. The complete sensitivity matrix is then compared, entry by entry, with end-to-end central finite differences at the four perturbation levels of \cref{tab:fd-levels}, which exercises those operators through the forward solver itself. Complete per-entry values for all five states are given in \cref{app:5x5-full}.

\subsubsection{Direct--adjoint consistency}
\label{sec:verification:testa}

\begin{figure}[tbp]
\centering
\includegraphics[width=0.600\linewidth]{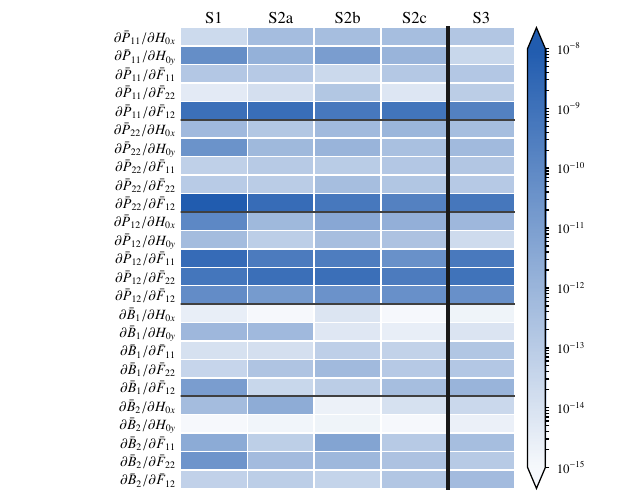}
\small
\caption{Adjoint--direct agreement across the five loading states. Colours show the entrywise relative difference $|S^{\mathrm{adj}} - S^{\mathrm{dir}}|/|S^{\mathrm{dir}}|$. The vertical line separates the four $\SI{0.25}{\tesla}$ states from the $\SI{0.50}{\tesla}$ strong-field extension.}
\label{fig:adjdir}
\end{figure}

At every loading state the sensitivity matrix was evaluated through two algebraic routes: direct sensitivity, with one linearised solve per input, and adjoint sensitivity, with one transposed solve per output. Both are obtained from the single block-equilibrated factorisation of \cref{sec:adjoint:solver}, whose transposed solves satisfy the residual criterion of \cref{eq:rbs} with a largest value of $1.5\times 10^{-10}$. The two routes agree at every entry and every state, the largest relative difference being $1.8\times 10^{-8}$ (\cref{fig:adjdir}).

This verifies the adjoint-specific operations: the transposed solve, the block equilibration, and the sign, indexing and contraction conventions. It does not validate the derivative operators, which cancel from the comparison; those are assessed by the end-to-end finite differences of \cref{sec:verification:sweep}.

\subsubsection{Finite-difference comparison at the production tolerance}
\label{sec:verification:sweep}
\label{sec:verification:states}

Central finite-difference sensitivities were evaluated at the four perturbation levels of \cref{tab:fd-levels} for all five loading states. The base and perturbed problems were solved consistently at the production staggered tolerance of $10^{-3}$, using the convergence criteria summarised in \cref{tab:forward-convergence}. At each loading state, the five inputs were perturbed in both positive and negative directions at every perturbation level. As all five outputs were recovered from each perturbed solution, the assessment required $200$ nonlinear forward solutions in total, all of which converged.

\begin{table}[!htbp]
\centering
\caption{Perturbation levels used in the end-to-end finite-difference assessment.}
\label{tab:fd-levels}
\begin{footnotesize}
\begin{tabular}{@{}l c c c@{}}
\toprule
Level & $\Delta\bar{F}_{11}/\bar{F}_{11},\ \Delta\bar{F}_{22}/\bar{F}_{22}$ & $\Delta\bar{F}_{12}$ & $\Delta H_{0x},\ \Delta H_{0y}$\,[$\si{\ampere\per\metre}$] \\
\midrule
$L_{1}$ & $2.5\times 10^{-4}$ & $2.5\times 10^{-4}$ & $250$ \\
$L_{2}$ & $5.0\times 10^{-4}$ & $5.0\times 10^{-4}$ & $500$ \\
$L_{3}$ & $1.0\times 10^{-3}$ & $1.0\times 10^{-3}$ & $1000$ \\
$L_{4}$ & $1.5\times 10^{-3}$ & $1.5\times 10^{-3}$ & $1500$ \\
\bottomrule
\end{tabular}
\end{footnotesize}
\end{table}

For each component, the representative finite-difference sensitivity was defined as the median of the four estimates,
\begin{equation}
\label{eq:fd-median}
\widetilde{S}_{ij}^{\mathrm{FD}}
=
\operatorname{median}
\left(
S_{ij,L_{1}}^{\mathrm{FD}},
S_{ij,L_{2}}^{\mathrm{FD}},
S_{ij,L_{3}}^{\mathrm{FD}},
S_{ij,L_{4}}^{\mathrm{FD}}
\right),
\end{equation}
and its difference from the adjoint sensitivity was measured by
\begin{equation}
\label{eq:fd-delta}
\delta_{ij}^{\mathrm{FD}}
=
100\,
\frac{
\left|\widetilde{S}_{ij}^{\mathrm{FD}}-S_{ij}^{\mathrm{adj}}\right|
}{
\left|S_{ij}^{\mathrm{adj}}\right|
}.
\end{equation}

This relative measure becomes misleading when the adjoint sensitivity is close to zero. The normalised adjoint signal, $\sigma_{ij}$, was therefore introduced by comparing the magnitude of each sensitivity with the largest adjoint magnitude in the same dimensionally consistent block and at the same loading state. Components with $\sigma_{ij}<10^{-2}$ were classified as low signal and were not compared against the $10\,\%$ criterion, being too small for a relative comparison to be meaningful. Among the remaining components, $\delta_{ij}^{\mathrm{FD}}\leq 10\,\%$ was classified as agreement. Differences above $10\,\%$ were classified as perturbation sensitive when the estimates changed sign or their range across $L_{1}$--$L_{4}$ exceeded $10\,\%$ of their median, and as systematic differences otherwise. The normalised signal distinguishes genuine discrepancies from percentages amplified by a near-zero denominator, while the four perturbation levels determine whether a finite-difference estimate is stable with respect to perturbation size. The normalised signal is defined by
\begin{equation}
\label{eq:fd-signal}
\sigma_{ij}
=
\frac{
\left|S_{ij}^{\mathrm{adj}}\right|
}{
\displaystyle\max_{(m,n)\in\mathcal{B}_{ij}}\left|S_{mn}^{\mathrm{adj}}\right|
},
\end{equation}
where $\mathcal{B}_{ij}$ denotes the dimensionally consistent block containing component $(i,j)$ at the same loading state.

\begin{figure}[tbp]
\centering
\includegraphics[width=0.633\linewidth]{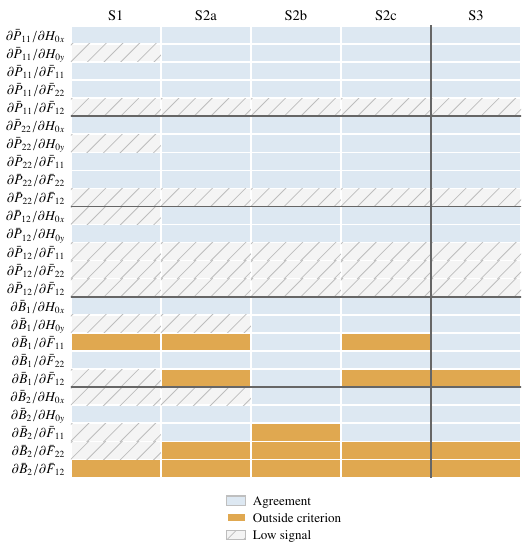}
\small
\caption{Classification of the finite-difference comparison across the five loading states, one row per tangent component. Blue denotes agreement, orange a component outside the $10\,\%$ criterion, and hatching a low-signal component, $\sigma_{ij}<10^{-2}$, too small for a relative comparison. The underlying values are reported in \cref{tab:c1-full}.}
\label{fig:fd-screen}
\end{figure}

The resulting classifications are summarised in \cref{fig:fd-screen}, while the adjoint values, normalised signals, and differences at $L_{1}$--$L_{4}$ are reported in \cref{tab:c1-full}. For S1, S2a, S2b, S2c, and S3, respectively, the numbers of agreeing components are $10$, $14$, $17$, $16$, and $17$, while the corresponding numbers of low-signal components are $13$, $7$, $5$, $5$, and $5$. The remaining resolved disagreements number $2$, $4$, $3$, $4$, and $3$. Of these $16$ disagreements, $4$ are perturbation sensitive and $12$ are systematic differences.

\Cref{fig:fd-screen} shows that all $16$ resolved differences occur in the induction--deformation block, $\partial\Bbar/\partial\Fbar$, whereas every adequately signalled component in the other three blocks agrees with the adjoint. For the deformation perturbations, the staggered convergence criterion was satisfied after the first magnetic--mechanical cycle. The staggered tolerance of $10^{-3}$ is comparable to the perturbation sizes in \cref{tab:fd-levels}, so the remaining solver error can distort the finite-difference estimates. This blockwise pattern motivates the tighter-tolerance assessment in the following subsection.

\FloatBarrier
\subsubsection{Influence of the staggered tolerance on finite-difference verification}
\label{sec:verification:tolerance}

The blockwise pattern identified above motivates an assessment of whether the finite-difference comparison depends on the staggered convergence tolerance. The complete five-state analysis was therefore repeated at $\varepsilon_{\mathrm{stag}}=10^{-4}$ and $10^{-5}$, while retaining the same discretisation, sensitivity operators, loading states, and perturbation levels. At each tolerance, the base and perturbed problems were solved consistently, with every base state reconverged before applying the perturbations.

\Cref{tab:tolerance} first examines whether the adjoint sensitivities themselves depend on the staggered tolerance. For this purpose, the complete adjoint matrices obtained independently at $\varepsilon_{\mathrm{stag}}=10^{-3}$, $10^{-4}$, and $10^{-5}$ were compared across all five loading states. The relative variations of the resolved sensitivities are of order $10^{-4}$--$10^{-3}$, with a maximum of $2.1\times 10^{-3}$, equivalent to only $0.21\,\%$. This close agreement demonstrates that the adjoint sensitivities are effectively insensitive to the staggered tolerance and that stable derivatives can be recovered using the production tolerance of $10^{-3}$. By contrast, among the $90$ adequately signalled components, finite-difference agreement with the adjoint increases from $74/90$ components at $10^{-3}$ to $84/90$ at $10^{-4}$ and $90/90$ at $10^{-5}$. Simultaneously, the number of perturbed solutions accepted after a single staggered cycle decreases from $132/200$ to $59/200$ and then to zero. At the looser tolerance, many perturbed solutions are therefore accepted after only one magnetic--mechanical exchange, without a subsequent magnetic update at the mechanically corrected configuration. Tightening the tolerance requires additional staggered cycles, allowing the updated displacement and magnetic response to be exchanged repeatedly and the magneto-mechanical cross-coupling to be resolved more completely. This explains the progressive improvement of the finite-difference estimates.

\begin{figure}[tbp]
\centering
\includegraphics[width=0.640\linewidth]{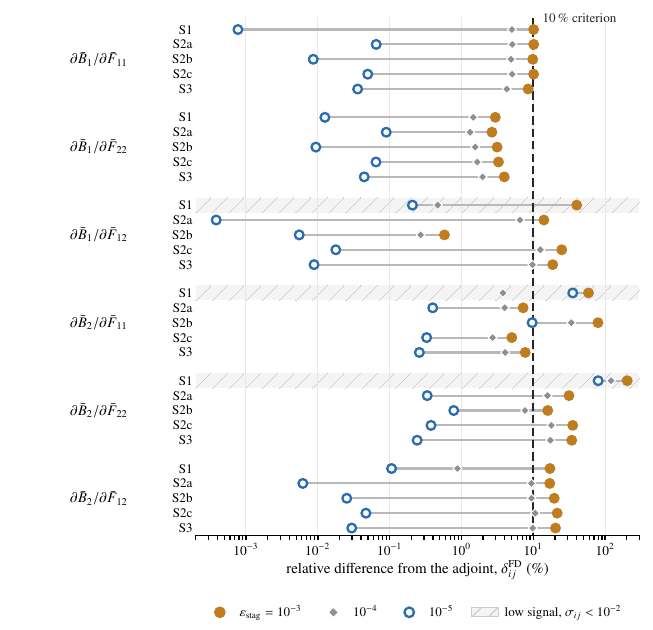}
\small
\caption{Effect of the staggered coupling tolerance on the induction--deformation block, which contains every resolved disagreement at the production tolerance. Each row is one component--state combination, and the three markers give the relative difference from the adjoint at $\varepsilon_{\mathrm{stag}}=10^{-3}$, $10^{-4}$ and $10^{-5}$. The dashed line is the $10\,\%$ criterion; hatched rows are low-signal combinations, too small for a relative comparison.}
\label{fig:tolerance}
\end{figure}

\Cref{fig:tolerance} shows this progression within the induction--deformation block. For every adequately signalled component, the difference from the adjoint decreases monotonically with the staggered tolerance. For example, the difference for $\partial\bar B_{1}/\partial\bar F_{11}$ at S1 decreases from $10.1\,\%$ at $10^{-3}$ to $5.0\,\%$ at $10^{-4}$ and $7.7\times 10^{-4}\,\%$ at $10^{-5}$. Similarly, the difference for $\partial\bar B_{2}/\partial\bar F_{12}$ at S2c decreases from $21.5\,\%$ to $10.6\,\%$ and finally to $0.047\,\%$. Two S1 components retain differences of $35\,\%$ and $80\,\%$ at $10^{-5}$, but their normalised signals are only $3.4\times 10^{-3}$ and $1.1\times 10^{-3}$; they are therefore classified as low signal and are not compared against the criterion. At $10^{-5}$, the four perturbation-sensitive and twelve systematic differences identified at the production tolerance all satisfy the $10\,\%$ criterion, with the perturbation levels unchanged. This indicates that the dependence on perturbation level observed at $10^{-3}$ arises from the limited accuracy of the perturbed solutions at this tolerance rather than from the perturbation size itself.

Together, these results support the interpretation that the discrepancies observed at the production tolerance arise because this tolerance is not small compared with the finite-difference perturbations, and not from the sensitivity formulation. Accordingly, $10^{-3}$ is retained for the adjoint sensitivity calculations, while $10^{-5}$ is adopted for their finite-difference verification.

\begin{table}[tbp]
\centering
\caption{Effect of the staggered tolerance on adjoint stability and finite-difference agreement across the five loading states. Here, $\max\Delta^{\mathrm{adj}}$ denotes the largest relative change in the adjoint sensitivities between $10^{-3}$ and $10^{-5}$. Agreement counts include adequately signalled components ($\sigma_{ij}\geq 10^{-2}$) satisfying $\delta_{ij}^{\mathrm{FD}}\leq 10\,\%$; the final columns report perturbed solutions accepted after one staggered cycle.}
\label{tab:tolerance}
\begin{footnotesize}
\setlength{\tabcolsep}{5pt}
\begin{tabular}{@{}l c c c c c c c@{}}
\toprule
 & & \multicolumn{3}{c}{adequately signalled components} & \multicolumn{3}{c}{perturbed solves ending} \\
 & & \multicolumn{3}{c}{in agreement with the adjoint} & \multicolumn{3}{c}{after one staggered cycle} \\
\cmidrule(lr){3-5}\cmidrule(lr){6-8}
State & $\max\Delta^{\mathrm{adj}}$ & $10^{-3}$ & $10^{-4}$ & $10^{-5}$ & $10^{-3}$ & $10^{-4}$ & $10^{-5}$ \\
\midrule
  S1 & $2.6\times 10^{-4}$ & $10/12$ & $12/12$ & $12/12$ & $24/40$ & $11/40$ & $0/40$ \\
  S2a & $4.7\times 10^{-4}$ & $14/18$ & $17/18$ & $18/18$ & $27/40$ & $12/40$ & $0/40$ \\
  S2b & $2.0\times 10^{-3}$ & $17/20$ & $19/20$ & $20/20$ & $24/40$ & $12/40$ & $0/40$ \\
  S2c & $2.6\times 10^{-4}$ & $16/20$ & $17/20$ & $20/20$ & $27/40$ & $12/40$ & $0/40$ \\
  S3 & $2.1\times 10^{-3}$ & $17/20$ & $19/20$ & $20/20$ & $30/40$ & $12/40$ & $0/40$ \\
\midrule
  All states & $2.1\times 10^{-3}$ & $74/90$ & $84/90$ & $90/90$ & $132/200$ & $59/200$ & $0/200$ \\
\bottomrule
\end{tabular}
\relax{}
\end{footnotesize}
\end{table}

\FloatBarrier
\subsection{Computational cost and solver requirements}
\label{sec:verification:cost}

The tolerance study has an immediate computational consequence for sensitivity verification. The adjoint sensitivities remain effectively unchanged over the examined staggered tolerances, so they can be evaluated from the production solution obtained at $\varepsilon_{\mathrm{stag}}=10^{-3}$. Finite differences reproduce the complete resolved tangent only when the forward problems are converged at $\varepsilon_{\mathrm{stag}}=10^{-5}$. The comparison therefore evaluates each route at the solver accuracy it requires: the adjoint route combines the production forward solution with the adjoint evaluation, whereas the finite-difference route combines the tightened forward solution with the complete four-level perturbation sweep.

\begin{figure}[htbp]
\centering
\includegraphics[width=0.900\linewidth]{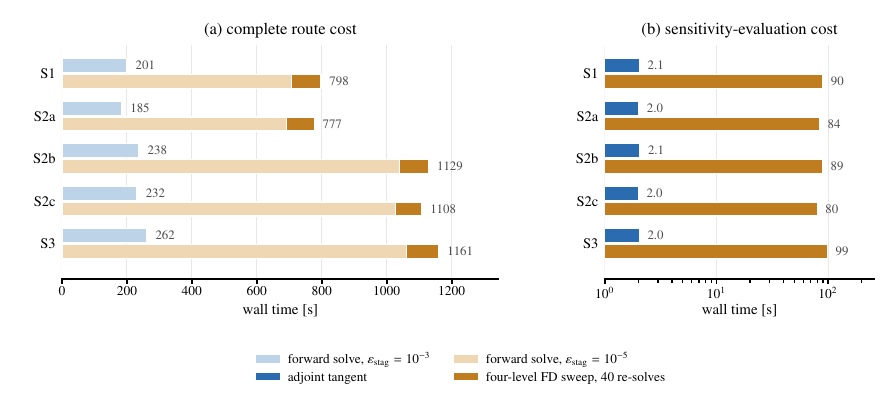}
\setlength{\abovecaptionskip}{4pt}
\small
\caption{Computational cost across the five loading states. (a)~Complete cost of the adjoint and finite-difference routes at their required staggered tolerances. (b)~Sensitivity-evaluation cost on a logarithmic axis beginning at \SI{1}{\second}: one factorisation and five transposed adjoint solves versus a four-level finite-difference sweep of $40$ nonlinear perturbation analyses. Bar labels report wall times in seconds.}
\label{fig:cost}
\end{figure}

\Cref{tab:timing} and \cref{fig:cost}(a) compare the complete route costs at each loading state. The adjoint route requires $185$--\SI{262}{\second} per state, whereas the finite-difference route requires $777$--\SI{1161}{\second}, giving an FD-to-adjoint cost ratio of $4.0$--$4.8$. The tightened forward solution accounts for approximately $89$--$93\,\%$ of the finite-difference cost at each state, while the four-level perturbation sweep requires only $80$--\SI{99}{\second}. The additional cost of finite-difference verification is therefore governed primarily by the tighter convergence required throughout the nonlinear loading path rather than by the perturbation sweep alone.

\Cref{fig:cost}(b) isolates the sensitivity-evaluation cost. The adjoint calculation requires one block-equilibrated factorisation followed by five transposed linear solves, with a cost of approximately $2.0$--\SI{2.1}{\second} per state and no additional nonlinear analysis. The four-level finite-difference sweep instead requires $40$ nonlinear perturbation analyses per state and costs $80$--\SI{99}{\second}. The solve count provides the machine-independent interpretation of this comparison: the adjoint recovers the complete tangent from a single converged state, whereas finite differences require a separate nonlinear analysis for every positive and negative perturbation.

The direct method uses the same factorisation as the adjoint method but performs one forward linear solve per input instead of one transposed solve per output. With five inputs and five outputs, the two methods require the same number of linear solves and consequently have comparable costs. Their scaling differs when the parameter space is enlarged: each additional input increases the number of direct solves, whereas the adjoint cost remains determined by the five homogenised outputs.

\begin{table}[htbp]
\centering
\caption{Wall-clock cost of obtaining the complete $5\times 5$ tangent at each loading state. The adjoint route combines the production forward solution at $\varepsilon_{\mathrm{stag}}=10^{-3}$ with one block-equilibrated factorisation and five transposed solves. The finite-difference route combines the tightened forward solution at $\varepsilon_{\mathrm{stag}}=10^{-5}$ with $40$ nonlinear perturbation analyses. The final column gives the ratio of the two route totals.}
\label{tab:timing}
\begin{footnotesize}
\setlength{\tabcolsep}{5pt}
\begin{tabular}{@{}l r r r r r r r@{}}
\toprule
 & \multicolumn{3}{c}{adjoint route, $\varepsilon_{\mathrm{stag}}=10^{-3}$} & \multicolumn{3}{c}{finite-difference route, $\varepsilon_{\mathrm{stag}}=10^{-5}$} & \\
\cmidrule(lr){2-4}\cmidrule(lr){5-7}
State & forward & adjoint & total & forward & sweep & total & FD/adjoint \\
\midrule
  S1 & $199.1$ & $2.05$ & $201.2$ & $707.6$ & $90.0$ & $797.6$ & $4.0$ \\
  S2a & $182.6$ & $2.03$ & $184.6$ & $692.4$ & $84.2$ & $776.5$ & $4.2$ \\
  S2b & $235.8$ & $2.07$ & $237.9$ & $1039.6$ & $89.5$ & $1129.1$ & $4.7$ \\
  S2c & $230.1$ & $2.01$ & $232.1$ & $1027.8$ & $80.3$ & $1108.1$ & $4.8$ \\
  S3 & $260.2$ & $2.05$ & $262.2$ & $1061.5$ & $99.1$ & $1160.6$ & $4.4$ \\
\midrule
  All states & $1107.8$ & $10.20$ & $1118.0$ & $4528.9$ & $443.1$ & $4972.0$ & $4.4$ \\
\bottomrule
\end{tabular}
\relax{}
\end{footnotesize}
\end{table}

\FloatBarrier

\section{Discussion and limitations}
\label{sec:discussion}

The central contribution of this work is a fully coupled differentiable formulation that enables the staggered RVE solver to recover the complete constitutive sensitivity matrix from a single converged state. The formulation includes the mechanical, magnetic, and magneto-mechanical coupling blocks relating the homogenised stress and magnetic induction to the imposed mechanical and magnetic loading. Direct--adjoint consistency across all five loading states verifies the algebraic implementation, while agreement with end-to-end finite differences at the tightened staggered tolerance independently verifies the shared derivative operators. Together, these assessments demonstrate that the complete tangent is recovered accurately across the investigated loading conditions without requiring perturbation-size selection or repeated nonlinear solutions.

The tolerance study reveals an important distinction between the differentiable and finite-difference approaches. Over the examined range, the adjoint sensitivities remain robust with respect to the staggered convergence tolerance and, since no perturbed solutions are introduced, are independent of perturbation-size selection. Finite-difference reliability instead depends jointly on the perturbation magnitude and the accuracy of the nonlinear solutions used in the difference quotient. Although $\varepsilon_{\mathrm{stag}}=10^{-5}$ was sufficient for all adequately signalled components examined here, this tolerance should not be regarded as universally sufficient. Stronger coupling, greater nonlinearity, or smaller perturbations may require renewed calibration of both the perturbation size and the solver tolerance. The adjoint method avoids this finite-difference trade-off, although its accuracy still depends on a consistent linearisation and an adequately converged underlying state.

The formulation also provides a natural path towards higher-dimensional parameter spaces. The present tangent contains five macroscopic inputs and five homogenised outputs, so the direct and adjoint methods require the same number of linear solves and consequently have comparable costs. Additional loading, material, or microstructural parameters can be incorporated by differentiating the residual and output operators with respect to those parameters. As the number of inputs increases while the output set remains fixed, the number of direct solves grows proportionally, whereas the adjoint solve count remains determined by the five outputs. The computational advantage of the adjoint formulation therefore increases with the dimension of the input parameter space.

Extending the parameter space must, however, be distinguished from extending the underlying physical and numerical model. The present implementation assumes two-dimensional plane strain, quasi-static equilibrium, and a single-valued, hysteresis-free magnetic constitutive law. The same adjoint construction can be carried into three dimensions, although the memory requirements of sparse direct factorisation may then necessitate a coupling-aware iterative solver. Similarly, magnetic hysteresis can be incorporated by introducing a history-dependent constitutive model, its internal variables, and the corresponding sensitivities of their evolution equations.

These extensions are motivated by the broader uses of reliable constitutive gradients. The verified sensitivities produced by the present framework provide the information required for Sobolev-supervised constitutive-surrogate training and other gradient-based applications, including parameter identification, inverse loading, and magnetic-actuation control. The present work establishes the differentiable homogenisation foundation on which these applications and extensions can be developed.

\section{Conclusions}
\label{sec:conclusion}

Microstructure-resolved homogenisation provides the effective magneto-mechanical response of MREs, while multiscale simulations and gradient-based applications additionally require consistent derivatives of that response. This study brings these two requirements together within a unified finite-element homogenisation framework: the forward solver returns the homogenised stress and magnetic induction, and the adjoint formulation provides their sensitivities with respect to combined mechanical and magnetic loading. The main findings are:
\begin{itemize}
\item The forward homogenisation framework was verified against COMSOL Multiphysics under representative mechanical, magnetic, and coupled loading paths, with median errors not exceeding $2.2\,\%$ in the compared homogenised stress components.
\item The adjoint formulation evaluates the sensitivities of the homogenised stress and magnetic induction with respect to three deformation and two magnetic-field inputs. Its implementation was algebraically verified against a forward-mode direct-sensitivity calculation, and the maximum direct--adjoint relative difference over all sensitivity components at all five loading states was $1.8\times 10^{-8}$.
\item End-to-end finite differences revealed a strong dependence on the staggered convergence tolerance. At the production tolerance of $10^{-3}$, $74$ of the $90$ adequately signalled components agreed with the adjoint within $10\,\%$, with the resolved discrepancies confined to the induction--deformation block. Tightening the tolerance to $10^{-5}$ brought all $90$ components into agreement, while the adjoint sensitivities changed by no more than $0.21\,\%$ over the same range. The adjoint formulation is therefore robust to the examined solver tolerances and avoids finite-difference perturbation-size selection.
\item The adjoint sensitivity evaluation required only $2.0$--\SI{2.1}{\second} per state, compared with $80$--\SI{99}{\second} and $40$ nonlinear perturbation analyses for finite differences, making the finite-difference evaluation approximately $40$--$48$ times more expensive. When the forward solution required by each method is also included, the complete adjoint and finite-difference routes required $185$--\SI{262}{\second} and $777$--\SI{1161}{\second} per state, respectively.
\end{itemize}

Within the adopted two-dimensional plane-strain setting, the framework is not tied to a particular microstructure and can accommodate mesh-resolved two-phase RVEs with different particle arrangements, sizes, and volume fractions, provided that they satisfy the implemented periodic boundary conditions. Direct and adjoint differentiation have comparable costs for the present equal numbers of inputs and outputs, whereas the adjoint route becomes increasingly advantageous as additional loading, material, or microstructural parameters are introduced. This capability provides a practical foundation for multiscale simulation, derivative-enriched dataset generation, Sobolev-supervised constitutive-surrogate training, inverse-loading analysis, and magnetic-actuation control.

\section*{Acknowledgements}
This work was supported by the Engineering and Physical Sciences Research Council (EPSRC) [grant number EP/W524608].

\section*{Data availability}
The source code and data supporting the findings of this study will be made openly available in a public repository prior to publication.

\section*{Declaration of generative AI and AI-assisted technologies in the manuscript preparation process}
During the preparation of this work, the authors used ChatGPT (OpenAI) and Claude (Anthropic) in order to improve the language and structure of the manuscript. After using these tools, the authors reviewed and edited the content as needed and take full responsibility for the content of the published article.

\clearpage
\appendix
\setcounter{table}{0}
\setcounter{figure}{0}

\section{Neo-Hookean $F$-bar formulation and analytical tangent}
\label{app:fbar}

\subsection{$F$-bar formulation}
\label{app:fbar:formulation}

Fully integrated low-order elements may exhibit volumetric locking under nearly incompressible conditions because their displacement interpolation cannot accommodate the volume constraints imposed throughout the element. The mean-dilatation $F$-bar method is therefore applied to the mechanical response of the matrix~\citep{SouzaNeto1996}. This method replaces the local volume change by its value at the element centre while retaining the local distortional deformation. The associated element-level modification of the deformation gradient is written $\tilde{\mF}$ to distinguish it from the macroscopic driver $\Fbar$. For this auxiliary construction, $\mF$ denotes the full three-dimensional embedding of the physical plane-strain deformation gradient, with $F_{33}=1$ and zero out-of-plane shear components, and the modification
\begin{equation}
\label{eq:fbar-definition}
\tilde{\mF}
=
\left(\frac{J_{0}}{J}\right)^{1/3}\mF,
\end{equation}
therefore satisfies $\det\tilde{\mF}=J_{0}$, where $J_{0}$ is the volume ratio evaluated at the element centroid and $J = \det\mF$ its Gauss-point value. The physical deformation retains $F_{33}=1$; the auxiliary component $\tilde{F}_{33}=(J_{0}/J)^{1/3}$ enters only the evaluation of the isochoric stress, and the stress and tangent expressions below use the in-plane components. Evaluating the isochoric stress of \cref{eq:nh-energy} at $\tilde{\mF}$ introduces the scaling factor and first invariant
\begin{equation}
\label{eq:fbar-invariant}
s = \left(J_{0}J\right)^{-1/3},
\qquad
I_{1} = \operatorname{tr}\mC+1,
\end{equation}
in which $s$ carries the $F$-bar modification of the distortional response while $J_{0}$ determines the volumetric response. For a uniformly deforming element, $J_{0}=J$ and $s=J^{-2/3}$, so that the unmodified stress obtained by differentiating \cref{eq:nh-energy} is recovered exactly. This treatment imposes a common element-level volume change while preserving the local distortional deformation, thereby reducing artificial volumetric stiffness. The $F$-bar modification is applied only to the mechanical response of the matrix; the physical deformation gradient $\mF$ and the local determinant $J$ are retained in the magnetic constitutive relations and magneto-mechanical coupling terms. The implemented element stress and its consistent tangent are given in \cref{app:fbar:tangent}.

\subsection{Implemented stress and consistent tangent}
\label{app:fbar:tangent}

This appendix states the matrix element residual exactly as implemented. The $F$-bar treatment acts at the stress level: the isochoric stress of \cref{eq:nh-energy} is evaluated at the modified gradient $\tilde{\mF}$ of \cref{eq:fbar-definition}, while the volumetric pressure is evaluated once per element from $J_{0}$.

Using $J_{0}$, $s$, and $I_{1}$ defined in \cref{eq:fbar-definition,eq:fbar-invariant}, the implemented first Piola--Kirchhoff stress of a matrix element is
\begin{equation}
\label{eq:fbar-residual}
\mP^{\mathrm{mech}}
\;=\;
\underbrace{2C_{1}\,s\left(\mF - \tfrac{1}{3}I_{1}\,\mF^{-\mathsf T}\right)}_{\text{isochoric}}
\;+\;
\underbrace{\frac{2}{D_{1}}\,(J_{0} - 1)\,J\,\mF^{-\mathsf T}}_{\text{volumetric}},
\end{equation}
and the element residual is $\bm{r}_{a} = \int_{\Omega_{0}^{e}} \mP^{\mathrm{tot}} \,\partial N_{a}/\partial \bm{X}\, dV_{0}$ with $\mP^{\mathrm{tot}}$ from \cref{eq:P-tot-split}. The volumetric term is the mean-dilatation form of \citet{SouzaNeto1996}: the pressure is evaluated once per element from $J_{0}$ and applied at each Gauss point through the local $J\mF^{-\mathsf T}$. Particle elements use the unmodified SVK stress.

The element solver matrix comprises the local material contribution and a non-local rank-one term generated by the dependence of $J_{0}$ on all element degrees of freedom,
\begin{equation}
\label{eq:fbar-tangent}
K^{e}_{ia,jb} \;=\; \int_{\Omega_{0}^{e}} \mathbb{A}_{iKjL}\,
\frac{\partial N_{a}}{\partial X_{K}}\frac{\partial N_{b}}{\partial X_{L}}\, dV_{0}
\;+\; \left(\bm{f}_{\mathrm{L}} \otimes \bm{f}_{\mathrm{R}}\right)_{ia,jb}.
\end{equation}
Here the contraction is on the second and fourth slots of $\mathbb{A}$; the free indices $i,j$ are spatial and $a,b$ number the element nodes. The material tangent $\mathbb{A}_{iKjL} = \partial P^{\mathrm{tot}}_{iK}/\partial F_{jL}|_{J_{0}}$ is evaluated at fixed $J_{0}$, comprising the $F$-bar Neo-Hookean contribution of \cref{eq:fbar-residual} and the Maxwell geometric term, and $\bm{f}_{\mathrm{R}} = J_{0}\,\mF_{0}^{-\mathsf T}\,\nabla_{X} N|_{\bm{\xi}=\bm{0}}$, where $\mF_{0} = \mF|_{\bm{\xi}=\bm{0}}$, is the derivative of $J_{0}$ with respect to the element degrees of freedom. The left factor $\bm{f}_{\mathrm{L}}$ collects
\begin{equation}
\label{eq:fbar-dPdJ0}
\frac{\partial\mP^{\mathrm{mech}}}{\partial J_{0}}
\;=\;
-\,\frac{2C_{1}s}{3J_{0}}\left(\mF - \tfrac{1}{3}I_{1}\,\mF^{-\mathsf T}\right)
\;+\;
\frac{2J}{D_{1}}\,\mF^{-\mathsf T},
\end{equation}
weighted over the Gauss points. Only the mechanical stress depends on $J_{0}$, so the Maxwell contribution does not enter this rank-one term.

Because the element-centre Jacobian $J_{0}$ couples all element degrees of freedom, the element residual is not the gradient of a displacement-form potential, and the resulting element tangent is not symmetric. The measured asymmetry $\|\mK^{e} - \mK^{e\mathsf T}\|/\|\mK^{e}\|$ is of order $10^{-3}$ on the production mesh. The mechanical SVK tangent of the particle elements, which use no $F$-bar modification, is symmetric to machine precision.

\Cref{eq:fbar-tangent} is the exact linearisation of the mechanical contribution to the element residual; the Maxwell term retained in $\mathbb{A}$ is the corresponding derivative of $\mP^{M}$ at fixed Maxwell--Cauchy stress, given in \cref{eq:maxwell-tangent}. With the magnetic fields set to zero, so that the mechanical contribution is isolated, the matrix-element tangent was verified against central differences of the element residual on the production mesh, with a maximum relative deviation below $10^{-4}$. The SVK tangent used for particle elements was verified separately and exhibited the expected quadratic convergence with decreasing finite-difference step size.

\clearpage
\section{Periodic constraint matrices}
\label{app:pbc-matrix}

The affine decomposition in \cref{eq:pbc-split} is enforced by separating the complete set of nodal degrees of freedom into independent, slave and pinned degrees of freedom. On the square RVE, corresponding right--left and top--bottom boundary nodes are assigned the displacement jumps
\[
\Delta\uvec_{R}=(\Fbar-\mI)(L,0)^{\mathsf T},
\qquad
\Delta\uvec_{T}=(\Fbar-\mI)(0,L)^{\mathsf T},
\]
respectively. The corner opposite the reference corner receives the combined jump $\Delta\uvec_{R}+\Delta\uvec_{T}$. The corresponding magnetic-potential jumps are $-\bar{H}_{1}L$, $-\bar{H}_{2}L$ and $-(\bar{H}_{1}+\bar{H}_{2})L$. The displacement and magnetic potential at the reference corner are prescribed to remove rigid-body translation and the arbitrary additive constant in the potential.

Let $n_{r}$ denote the number of independent degrees of freedom. The constraint operator $\bm{T}\in\mathbb{R}^{n\times n_{r}}$ is defined by
\begin{equation}
\label{eq:T-entries}
T_{ij}=
\begin{cases}
1, & \text{if global DOF $i$ is the $j$th independent DOF,}\\
1, & \text{if global DOF $i$ is a slave whose master is the $j$th independent DOF,}\\
0, & \text{otherwise.}
\end{cases}
\end{equation}
Rows associated with the pinned reference degrees of freedom, as well as corner slave degrees of freedom attached to them, are therefore zero. Their prescribed values are carried by the affine vector $\bm{g}(\Fbar,\Hbar)$. Because the displacement and magnetic-potential constraints are constructed independently, the complete operator is block diagonal,
\[
\bm{T}=\operatorname{blockdiag}(\bm{T}_{u},\bm{T}_{\varphi}).
\]

For a linear constrained system $\bm{A}\bm{q}=\bm{f}$, substitution of $\bm{q}=\bm{T}\bm{q}_{r}+\bm{g}$ gives
\begin{equation}
\label{eq:T-reduced}
\bm{T}^{\mathsf T}\bm{A}\bm{T}\bm{q}_{r}
=
\bm{T}^{\mathsf T}\!\left(\bm{f}-\bm{A}\bm{g}\right),
\qquad
\bm{q}=\bm{T}\bm{q}_{r}+\bm{g}.
\end{equation}
At fixed macroscopic loading, a Newton or quasi-Newton correction satisfies homogeneous constraint increments and is obtained from
\begin{equation}
\label{eq:T-newton-reduced}
\widetilde{\mK}_{r}\,\Delta\bm{q}_{r}
=
-\bm{T}^{\mathsf T}\mR(\bm{q}),
\qquad
\widetilde{\mK}_{r}
=
\bm{T}^{\mathsf T}\widetilde{\mK}\bm{T},
\qquad
\Delta\bm{q}=\bm{T}\Delta\bm{q}_{r}.
\end{equation}
For the sensitivity analysis, the same reduction is applied to the fully coupled Jacobian $\mK=\partial\mR/\partial\bm{q}$, giving $\mK_{r}=\bm{T}^{\mathsf T}\mK\bm{T}$ in the direct and adjoint systems of \cref{sec:adjoint}.

\section{Complete sensitivity-verification results}
\label{app:5x5-full}
\label{app:multistate}

\Cref{tab:c1-full} reports the componentwise results underlying the five-state sensitivity assessment of \cref{sec:verification:sweep} at the production staggered tolerance $\varepsilon_{\mathrm{stag}}=10^{-3}$. The entries are arranged according to the four blocks of the homogenised tangent: the mechanical and magnetic blocks and the two magneto-mechanical coupling blocks. The loading-state identifiers follow \cref{tab:statedef}.

For a fixed tangent component and loading state, $S^{\mathrm{adj}}$ denotes the adjoint sensitivity and $S_{\ell}^{\mathrm{FD}}$ denotes the central finite-difference estimate at perturbation level $L_{\ell}$, with $\ell=1,\ldots,4$. The relative difference of each level-specific estimate from the adjoint sensitivity is
\begin{equation}
\label{eq:fd-level-metric}
\delta_{L_{\ell}}(\%)
=
100
\frac{
\left|S_{\ell}^{\mathrm{FD}}-S^{\mathrm{adj}}\right|
}{
\left|S^{\mathrm{adj}}\right|
}.
\end{equation}
The remaining columns report the normalised adjoint signal $\sigma$ and the difference $\delta_{\mathrm{FD}}$ of the median finite-difference estimate, as defined in \cref{sec:verification:sweep}. With these quantities, the classification introduced in that section is summarised as
\begin{equation}
\label{eq:fd-class}
\mathrm{class}=
\begin{cases}
\text{low signal}, & \sigma<10^{-2},\\[2pt]
\text{agreement}, & \sigma\geq 10^{-2},\quad \delta_{\mathrm{FD}}\leq 10\,\%,\\[2pt]
\text{perturbation sensitive}, & \sigma\geq 10^{-2},\quad \delta_{\mathrm{FD}}>10\,\%,\\
 & \qquad\text{sign change or range across }L_{1}\text{--}L_{4}>10\,\%\text{ of median},\\[2pt]
\text{systematic difference}, & \text{otherwise}.
\end{cases}
\end{equation}
All reported differences are percentages.

\begin{footnotesize}
\setlength{\tabcolsep}{4pt}
\begin{longtable}{@{}l l r r r r r r r >{\hspace{5pt}}l@{}}
\caption{Componentwise comparison of the adjoint sensitivities with central finite-difference estimates at every loading state. For each tangent component the adjoint value $S^{\mathrm{adj}}$ is given in the block unit stated in the block heading, followed by the normalised adjoint signal $\sigma$ of \cref{eq:fd-signal}, the relative difference $\delta_{\mathrm{FD}}$ of the median estimate of \cref{eq:fd-delta}, and the relative difference $\delta_{L_{\ell}}$ of the estimate at each of the four perturbation levels of \cref{tab:fd-levels}, defined in \cref{eq:fd-level-metric}. All differences are percentages. The classification follows \cref{eq:fd-class} and determines the cell colours of \cref{fig:fd-screen}.}\label{tab:c1-full}\\
\toprule
Entry & State & $S^{\mathrm{adj}}$ & $\sigma$ & $\delta_{\mathrm{FD}}$ & $\delta_{L_{1}}$ & $\delta_{L_{2}}$ & $\delta_{L_{3}}$ & $\delta_{L_{4}}$ & Classification \\
\midrule
\endfirsthead
\multicolumn{10}{@{}l}{\footnotesize\tablename~\thetable\ (continued)}\\
\toprule
Entry & State & $S^{\mathrm{adj}}$ & $\sigma$ & $\delta_{\mathrm{FD}}$ & $\delta_{L_{1}}$ & $\delta_{L_{2}}$ & $\delta_{L_{3}}$ & $\delta_{L_{4}}$ & Classification \\
\midrule
\endhead
\midrule
\multicolumn{10}{r@{}}{\footnotesize continued on the next page}\\
\endfoot
\bottomrule
\endlastfoot
  \addlinespace[3pt]
  \multicolumn{10}{@{}l}{\emph{mechanical block}\quad $\partial\Pbar/\partial\Fbar$\ [\si{\mega\pascal}]} \\
  \addlinespace[1pt]
  $\partial \bar P_{11}/\partial \bar F_{11}$ & S1 & $165.5$ & $1.000$ & $0.0178$ & $0.0052$ & $0.0020$ & $0.0335$ & $0.0861$ & agreement \\
   & S2a & $165.6$ & $1.000$ & $0.0224$ & $4.2\times 10^{-4}$ & $0.0067$ & $0.0382$ & $0.0908$ & agreement \\
   & S2b & $165.5$ & $1.000$ & $0.0206$ & $0.0025$ & $0.0050$ & $0.0362$ & $0.0882$ & agreement \\
   & S2c & $165.6$ & $1.000$ & $0.0220$ & $0.0013$ & $0.0064$ & $0.0376$ & $0.0896$ & agreement \\
   & S3 & $165.4$ & $1.000$ & $0.0140$ & $0.0093$ & $0.0017$ & $0.0296$ & $0.0816$ & agreement \\
  \addlinespace[1.5pt]
  $\partial \bar P_{11}/\partial \bar F_{22}$ & S1 & $110.5$ & $0.667$ & $0.0076$ & $0.0024$ & $9.5\times 10^{-4}$ & $0.0143$ & $0.0365$ & agreement \\
   & S2a & $110.4$ & $0.667$ & $0.0098$ & $1.6\times 10^{-4}$ & $0.0031$ & $0.0164$ & $0.0386$ & agreement \\
   & S2b & $110.5$ & $0.667$ & $0.0086$ & $0.0011$ & $0.0021$ & $0.0150$ & $0.0365$ & agreement \\
   & S2c & $110.4$ & $0.667$ & $0.0097$ & $4.6\times 10^{-5}$ & $0.0033$ & $0.0162$ & $0.0377$ & agreement \\
   & S3 & $110.5$ & $0.668$ & $0.0070$ & $0.0024$ & $6.1\times 10^{-4}$ & $0.0135$ & $0.0350$ & agreement \\
  \addlinespace[1.5pt]
  $\partial \bar P_{11}/\partial \bar F_{12}$ & S1 & $0.003224$ & $1.9\times 10^{-5}$ & $341$ & $3.75\times 10^{5}$ & $8.85\times 10^{4}$ & $2.91\times 10^{4}$ & $2.84\times 10^{4}$ & low signal \\
   & S2a & $-0.001225$ & $7.4\times 10^{-6}$ & $3.38\times 10^{4}$ & $6.73\times 10^{4}$ & $4.43\times 10^{5}$ & $4.00\times 10^{4}$ & $2.77\times 10^{4}$ & low signal \\
   & S2b & $-0.03491$ & $2.1\times 10^{-4}$ & $40.4$ & $832$ & $56.8$ & $14.1$ & $24.0$ & low signal \\
   & S2c & $-0.04755$ & $2.9\times 10^{-4}$ & $13.9$ & $246$ & $13.1$ & $5.6$ & $14.7$ & low signal \\
   & S3 & $-0.03626$ & $2.2\times 10^{-4}$ & $63.2$ & $1687$ & $110$ & $4021$ & $16.2$ & low signal \\
  \addlinespace[1.5pt]
  $\partial \bar P_{22}/\partial \bar F_{11}$ & S1 & $110.6$ & $0.668$ & $0.0017$ & $0.0011$ & $0.0013$ & $0.0045$ & $0.0144$ & agreement \\
   & S2a & $110.6$ & $0.668$ & $0.0042$ & $0.0015$ & $0.0011$ & $0.0069$ & $0.0168$ & agreement \\
   & S2b & $110.6$ & $0.668$ & $0.0025$ & $0.0013$ & $3.7\times 10^{-4}$ & $0.0054$ & $0.0150$ & agreement \\
   & S2c & $110.6$ & $0.668$ & $0.0039$ & $1.9\times 10^{-4}$ & $0.0010$ & $0.0068$ & $0.0165$ & agreement \\
   & S3 & $110.7$ & $0.669$ & $0.0015$ & $0.0024$ & $0.0014$ & $0.0044$ & $0.0140$ & agreement \\
  \addlinespace[1.5pt]
  $\partial \bar P_{22}/\partial \bar F_{22}$ & S1 & $74.47$ & $0.450$ & $0.1191$ & $0.0023$ & $0.0410$ & $0.1972$ & $0.4575$ & agreement \\
   & S2a & $74.46$ & $0.450$ & $0.1227$ & $0.0062$ & $0.0446$ & $0.2008$ & $0.4612$ & agreement \\
   & S2b & $74.47$ & $0.450$ & $0.1246$ & $0.0089$ & $0.0474$ & $0.2018$ & $0.4591$ & agreement \\
   & S2c & $74.47$ & $0.450$ & $0.1220$ & $0.0063$ & $0.0448$ & $0.1992$ & $0.4564$ & agreement \\
   & S3 & $74.44$ & $0.450$ & $0.1079$ & $0.0075$ & $0.0307$ & $0.1851$ & $0.4426$ & agreement \\
  \addlinespace[1.5pt]
  $\partial \bar P_{22}/\partial \bar F_{12}$ & S1 & $3.605\times 10^{-4}$ & $2.2\times 10^{-6}$ & $2946$ & $3.35\times 10^{6}$ & $7.92\times 10^{5}$ & $2.60\times 10^{5}$ & $2.54\times 10^{5}$ & low signal \\
   & S2a & $-0.02188$ & $1.3\times 10^{-4}$ & $1902$ & $3771$ & $2.48\times 10^{4}$ & $2244$ & $1559$ & low signal \\
   & S2b & $-0.02423$ & $1.5\times 10^{-4}$ & $59.8$ & $1207$ & $84.2$ & $21.2$ & $35.4$ & low signal \\
   & S2c & $-0.05201$ & $3.1\times 10^{-4}$ & $10.8$ & $225$ & $10.2$ & $3.0$ & $11.4$ & low signal \\
   & S3 & $-0.1026$ & $6.2\times 10^{-4}$ & $17.0$ & $593$ & $33.8$ & $1428$ & $0.2283$ & low signal \\
  \addlinespace[1.5pt]
  $\partial \bar P_{12}/\partial \bar F_{11}$ & S1 & $0.002619$ & $1.6\times 10^{-5}$ & $6.6$ & $3.8$ & $2.9$ & $9.5$ & $21.2$ & low signal \\
   & S2a & $-0.001828$ & $1.1\times 10^{-5}$ & $51.5$ & $47.4$ & $46.5$ & $55.6$ & $71.5$ & low signal \\
   & S2b & $0.01375$ & $8.3\times 10^{-5}$ & $19.5$ & $2.7$ & $7.7$ & $31.2$ & $70.7$ & low signal \\
   & S2c & $0.001102$ & $6.7\times 10^{-6}$ & $181$ & $31.1$ & $34.3$ & $328$ & $820$ & low signal \\
   & S3 & $0.01239$ & $7.5\times 10^{-5}$ & $6.7$ & $11.8$ & $6.3$ & $19.8$ & $63.6$ & low signal \\
  \addlinespace[1.5pt]
  $\partial \bar P_{12}/\partial \bar F_{22}$ & S1 & $-4.348\times 10^{-5}$ & $2.6\times 10^{-7}$ & $1108$ & $457$ & $639$ & $1577$ & $3158$ & low signal \\
   & S2a & $-0.02228$ & $1.3\times 10^{-4}$ & $10.5$ & $9.2$ & $9.6$ & $11.3$ & $14.3$ & low signal \\
   & S2b & $0.008388$ & $5.1\times 10^{-5}$ & $66.1$ & $1.7$ & $22.9$ & $109$ & $254$ & low signal \\
   & S2c & $-0.01939$ & $1.2\times 10^{-4}$ & $18.3$ & $9.5$ & $0.3789$ & $36.9$ & $99.2$ & low signal \\
   & S3 & $-0.06999$ & $4.2\times 10^{-4}$ & $4.8$ & $12.5$ & $9.9$ & $0.3967$ & $17.7$ & low signal \\
  \addlinespace[1.5pt]
  $\partial \bar P_{12}/\partial \bar F_{12}$ & S1 & $0.2149$ & $0.001$ & $6.7$ & $162$ & $13.1$ & $3.0$ & $0.3661$ & low signal \\
   & S2a & $0.2429$ & $0.001$ & $1.9$ & $197$ & $14.7$ & $1.5$ & $2.3$ & low signal \\
   & S2b & $0.2142$ & $0.001$ & $1.6$ & $11.3$ & $0.3941$ & $2.8$ & $5.6$ & low signal \\
   & S2c & $0.2434$ & $0.001$ & $1.9$ & $3.4$ & $1.1$ & $2.8$ & $5.2$ & low signal \\
   & S3 & $0.1562$ & $9.4\times 10^{-4}$ & $7.0$ & $29.2$ & $2.9$ & $422$ & $11.2$ & low signal \\
  \addlinespace[1.5pt]
  \addlinespace[3pt]
  \multicolumn{10}{@{}l}{\emph{magneto-mechanical block}\quad $\partial\Pbar/\partial\Hbar$\ [$10^{-3}$\,\si{\pascal\metre\per\ampere}]} \\
  \addlinespace[1pt]
  $\partial \bar P_{11}/\partial H_{0x}$ & S1 & $607.9$ & $1.000$ & $0.0258$ & $0.0259$ & $0.0258$ & $0.0258$ & $0.0258$ & agreement \\
   & S2a & $431.2$ & $1.000$ & $0.0461$ & $0.0507$ & $0.0461$ & $0.0461$ & $0.0461$ & agreement \\
   & S2b & $623.4$ & $1.000$ & $0.0075$ & $0.0075$ & $0.0075$ & $0.0075$ & $0.0075$ & agreement \\
   & S2c & $435.5$ & $1.000$ & $0.0074$ & $0.0038$ & $0.0073$ & $0.0074$ & $0.0074$ & agreement \\
   & S3 & $863.8$ & $1.000$ & $0.0400$ & $0.0296$ & $0.0523$ & $0.0400$ & $0.0400$ & agreement \\
  \addlinespace[1.5pt]
  $\partial \bar P_{11}/\partial H_{0y}$ & S1 & $2.094$ & $0.003$ & $0.2987$ & $0.2988$ & $0.2987$ & $0.2987$ & $0.2986$ & low signal \\
   & S2a & $-141.5$ & $0.328$ & $0.0357$ & $0.4676$ & $0.0357$ & $0.0357$ & $0.0357$ & agreement \\
   & S2b & $-7.097$ & $0.011$ & $0.1067$ & $0.1067$ & $0.1067$ & $0.1067$ & $0.1067$ & agreement \\
   & S2c & $-148.2$ & $0.340$ & $0.0020$ & $0.1814$ & $0.0020$ & $0.0020$ & $0.0020$ & agreement \\
   & S3 & $-298.9$ & $0.346$ & $0.0236$ & $0.0247$ & $0.0744$ & $0.0225$ & $0.0225$ & agreement \\
  \addlinespace[1.5pt]
  $\partial \bar P_{22}/\partial H_{0x}$ & S1 & $-303.2$ & $0.499$ & $0.0103$ & $0.0103$ & $0.0103$ & $0.0103$ & $0.0103$ & agreement \\
   & S2a & $-213.9$ & $0.496$ & $0.0194$ & $0.0172$ & $0.0194$ & $0.0194$ & $0.0194$ & agreement \\
   & S2b & $-292.6$ & $0.469$ & $2.1\times 10^{-4}$ & $2.1\times 10^{-4}$ & $2.1\times 10^{-4}$ & $2.1\times 10^{-4}$ & $2.1\times 10^{-4}$ & agreement \\
   & S2c & $-238.2$ & $0.547$ & $0.0028$ & $2.1\times 10^{-4}$ & $0.0028$ & $0.0028$ & $0.0028$ & agreement \\
   & S3 & $-477.8$ & $0.553$ & $0.0129$ & $0.0108$ & $0.1928$ & $0.0129$ & $0.0130$ & agreement \\
  \addlinespace[1.5pt]
  $\partial \bar P_{22}/\partial H_{0y}$ & S1 & $0.6659$ & $0.001$ & $0.2404$ & $0.2398$ & $0.2406$ & $0.2404$ & $0.2404$ & low signal \\
   & S2a & $129$ & $0.299$ & $0.0612$ & $1.6$ & $0.0612$ & $0.0612$ & $0.0612$ & agreement \\
   & S2b & $-44.48$ & $0.071$ & $0.1991$ & $0.1991$ & $0.1991$ & $0.1991$ & $0.1991$ & agreement \\
   & S2c & $97.2$ & $0.223$ & $0.0308$ & $0.4145$ & $0.0308$ & $0.0308$ & $0.0308$ & agreement \\
   & S3 & $193.8$ & $0.224$ & $0.0698$ & $0.0411$ & $0.5017$ & $0.0698$ & $0.0698$ & agreement \\
  \addlinespace[1.5pt]
  $\partial \bar P_{12}/\partial H_{0x}$ & S1 & $1.431$ & $0.002$ & $0.4097$ & $0.4102$ & $0.4099$ & $0.4095$ & $0.4093$ & low signal \\
   & S2a & $169.6$ & $0.393$ & $0.0051$ & $0.0027$ & $0.0051$ & $0.0051$ & $0.0051$ & agreement \\
   & S2b & $-115.7$ & $0.186$ & $0.0779$ & $0.0778$ & $0.0779$ & $0.0779$ & $0.0779$ & agreement \\
   & S2c & $86.81$ & $0.199$ & $0.0350$ & $0.0292$ & $0.0350$ & $0.0350$ & $0.0350$ & agreement \\
   & S3 & $171.1$ & $0.198$ & $0.1068$ & $0.0914$ & $0.7616$ & $0.1067$ & $0.1069$ & agreement \\
  \addlinespace[1.5pt]
  $\partial \bar P_{12}/\partial H_{0y}$ & S1 & $238.3$ & $0.392$ & $0.0098$ & $0.0098$ & $0.0098$ & $0.0098$ & $0.0098$ & agreement \\
   & S2a & $168.7$ & $0.391$ & $0.0190$ & $0.7921$ & $0.0190$ & $0.0190$ & $0.0190$ & agreement \\
   & S2b & $238.3$ & $0.382$ & $0.0017$ & $0.0017$ & $0.0017$ & $0.0017$ & $0.0017$ & agreement \\
   & S2c & $168.3$ & $0.386$ & $0.0174$ & $0.2055$ & $0.0174$ & $0.0174$ & $0.0174$ & agreement \\
   & S3 & $335.5$ & $0.388$ & $0.0457$ & $0.0390$ & $0.3803$ & $0.0457$ & $0.0457$ & agreement \\
  \addlinespace[1.5pt]
  \addlinespace[3pt]
  \multicolumn{10}{@{}l}{\emph{magneto-mechanical block}\quad $\partial\Bbar/\partial\Fbar$\ [\si{\milli\tesla}]} \\
  \addlinespace[1pt]
  $\partial \bar B_{1}/\partial \bar F_{11}$ & S1 & $-607.9$ & $1.000$ & $10.1$ & $10.1$ & $10.1$ & $10.1$ & $10.1$ & systematic difference \\
   & S2a & $-431.2$ & $1.000$ & $10.1$ & $9.8$ & $10.1$ & $10.1$ & $10.2$ & systematic difference \\
   & S2b & $-623.4$ & $1.000$ & $9.8$ & $9.8$ & $9.8$ & $9.8$ & $9.8$ & agreement \\
   & S2c & $-435.5$ & $1.000$ & $10.1$ & $10.1$ & $10.1$ & $10.1$ & $10.1$ & systematic difference \\
   & S3 & $-863.8$ & $1.000$ & $8.5$ & $8.3$ & $8.4$ & $8.5$ & $8.5$ & agreement \\
  \addlinespace[1.5pt]
  $\partial \bar B_{1}/\partial \bar F_{22}$ & S1 & $303.2$ & $0.499$ & $3.0$ & $3.0$ & $3.0$ & $3.0$ & $3.0$ & agreement \\
   & S2a & $213.9$ & $0.496$ & $2.7$ & $2.9$ & $2.7$ & $2.6$ & $2.6$ & agreement \\
   & S2b & $292.6$ & $0.469$ & $3.1$ & $3.1$ & $3.1$ & $3.1$ & $3.1$ & agreement \\
   & S2c & $238.2$ & $0.547$ & $3.3$ & $3.3$ & $3.3$ & $3.3$ & $3.3$ & agreement \\
   & S3 & $477.8$ & $0.553$ & $3.9$ & $4.0$ & $4.0$ & $3.9$ & $3.9$ & agreement \\
  \addlinespace[1.5pt]
  $\partial \bar B_{1}/\partial \bar F_{12}$ & S1 & $-1.431$ & $0.002$ & $40.2$ & $45.6$ & $35.6$ & $39.5$ & $40.9$ & low signal \\
   & S2a & $-169.6$ & $0.393$ & $14.0$ & $21.0$ & $13.0$ & $13.7$ & $14.4$ & systematic difference \\
   & S2b & $115.7$ & $0.186$ & $0.5791$ & $1.3$ & $0.6561$ & $0.5020$ & $0.4738$ & agreement \\
   & S2c & $-86.81$ & $0.199$ & $24.8$ & $23.3$ & $24.7$ & $25.0$ & $25.1$ & systematic difference \\
   & S3 & $-171.1$ & $0.198$ & $18.6$ & $13.3$ & $17.9$ & $21.7$ & $19.2$ & perturbation sensitive \\
  \addlinespace[1.5pt]
  $\partial \bar B_{2}/\partial \bar F_{11}$ & S1 & $-2.096$ & $0.003$ & $58.6$ & $155$ & $69.3$ & $47.8$ & $43.9$ & low signal \\
   & S2a & $141.5$ & $0.328$ & $7.2$ & $5.6$ & $7.0$ & $7.4$ & $7.5$ & agreement \\
   & S2b & $7.1$ & $0.011$ & $79.4$ & $96.1$ & $81.2$ & $77.5$ & $76.9$ & perturbation sensitive \\
   & S2c & $148.2$ & $0.340$ & $5.0$ & $4.8$ & $5.0$ & $5.0$ & $5.0$ & agreement \\
   & S3 & $298.9$ & $0.346$ & $7.7$ & $7.0$ & $7.6$ & $7.8$ & $7.8$ & agreement \\
  \addlinespace[1.5pt]
  $\partial \bar B_{2}/\partial \bar F_{22}$ & S1 & $-0.6671$ & $0.001$ & $203$ & $339$ & $218$ & $188$ & $182$ & low signal \\
   & S2a & $-129$ & $0.299$ & $31.3$ & $32.1$ & $31.4$ & $31.3$ & $31.2$ & systematic difference \\
   & S2b & $44.48$ & $0.071$ & $15.9$ & $14.7$ & $15.7$ & $16.0$ & $16.0$ & systematic difference \\
   & S2c & $-97.21$ & $0.223$ & $35.3$ & $35.5$ & $35.3$ & $35.3$ & $35.3$ & systematic difference \\
   & S3 & $-193.8$ & $0.224$ & $34.2$ & $34.7$ & $34.3$ & $34.2$ & $34.1$ & systematic difference \\
  \addlinespace[1.5pt]
  $\partial \bar B_{2}/\partial \bar F_{12}$ & S1 & $-238.3$ & $0.392$ & $17.0$ & $9.0$ & $17.1$ & $17.1$ & $17.0$ & systematic difference \\
   & S2a & $-168.7$ & $0.391$ & $16.9$ & $4.8$ & $19.0$ & $17.6$ & $16.2$ & perturbation sensitive \\
   & S2b & $-238.3$ & $0.382$ & $19.5$ & $23.8$ & $20.0$ & $19.1$ & $18.9$ & systematic difference \\
   & S2c & $-168.3$ & $0.386$ & $21.5$ & $23.3$ & $21.7$ & $21.3$ & $21.2$ & systematic difference \\
   & S3 & $-335.5$ & $0.388$ & $20.4$ & $26.2$ & $21.1$ & $16.9$ & $19.6$ & perturbation sensitive \\
  \addlinespace[1.5pt]
  \addlinespace[3pt]
  \multicolumn{10}{@{}l}{\emph{magnetic block}\quad $\partial\Bbar/\partial\Hbar$\ [$10^{-6}$\,\si{\tesla\metre\per\ampere}]} \\
  \addlinespace[1pt]
  $\partial \bar B_{1}/\partial H_{0x}$ & S1 & $2.173$ & $1.000$ & $7.6\times 10^{-4}$ & $7.9\times 10^{-4}$ & $7.7\times 10^{-4}$ & $7.5\times 10^{-4}$ & $7.4\times 10^{-4}$ & agreement \\
   & S2a & $2.172$ & $1.000$ & $7.4\times 10^{-4}$ & $0.0037$ & $7.4\times 10^{-4}$ & $7.3\times 10^{-4}$ & $7.4\times 10^{-4}$ & agreement \\
   & S2b & $2.23$ & $1.000$ & $3.1\times 10^{-4}$ & $3.1\times 10^{-4}$ & $3.1\times 10^{-4}$ & $3.0\times 10^{-4}$ & $2.9\times 10^{-4}$ & agreement \\
   & S2c & $2.229$ & $1.000$ & $1.2\times 10^{-4}$ & $0.0033$ & $1.3\times 10^{-4}$ & $1.2\times 10^{-4}$ & $1.1\times 10^{-4}$ & agreement \\
   & S3 & $2.212$ & $1.000$ & $0.0155$ & $0.0110$ & $0.3525$ & $0.0199$ & $0.0200$ & agreement \\
  \addlinespace[1.5pt]
  $\partial \bar B_{1}/\partial H_{0y}$ & S1 & $0.003088$ & $0.001$ & $0.2751$ & $0.2751$ & $0.2752$ & $0.2750$ & $0.2750$ & low signal \\
   & S2a & $0.003707$ & $0.002$ & $1.2$ & $938$ & $1.2$ & $1.2$ & $1.2$ & low signal \\
   & S2b & $-0.2366$ & $0.106$ & $0.0058$ & $0.0058$ & $0.0058$ & $0.0058$ & $0.0058$ & agreement \\
   & S2c & $-0.2359$ & $0.106$ & $0.0063$ & $1.6$ & $0.0063$ & $0.0063$ & $0.0063$ & agreement \\
   & S3 & $-0.2424$ & $0.110$ & $0.1133$ & $0.1097$ & $3.2$ & $0.1169$ & $0.1170$ & agreement \\
  \addlinespace[1.5pt]
  $\partial \bar B_{2}/\partial H_{0x}$ & S1 & $0.003092$ & $0.001$ & $1.4$ & $1.4$ & $1.4$ & $1.4$ & $1.4$ & low signal \\
   & S2a & $0.003699$ & $0.002$ & $1.1$ & $5.0$ & $1.1$ & $1.1$ & $1.1$ & low signal \\
   & S2b & $-0.2366$ & $0.106$ & $0.0114$ & $0.0113$ & $0.0114$ & $0.0114$ & $0.0114$ & agreement \\
   & S2c & $-0.2359$ & $0.106$ & $0.0030$ & $0.0196$ & $0.0029$ & $0.0030$ & $0.0030$ & agreement \\
   & S3 & $-0.2422$ & $0.110$ & $0.0967$ & $0.1166$ & $8.5$ & $0.0765$ & $0.0768$ & agreement \\
  \addlinespace[1.5pt]
  $\partial \bar B_{2}/\partial H_{0y}$ & S1 & $0.9742$ & $0.448$ & $3.3\times 10^{-4}$ & $3.3\times 10^{-4}$ & $3.3\times 10^{-4}$ & $3.3\times 10^{-4}$ & $2.9\times 10^{-4}$ & agreement \\
   & S2a & $0.9745$ & $0.449$ & $2.4\times 10^{-4}$ & $7.1$ & $2.3\times 10^{-4}$ & $2.5\times 10^{-4}$ & $2.4\times 10^{-4}$ & agreement \\
   & S2b & $0.9743$ & $0.437$ & $6.5\times 10^{-4}$ & $6.6\times 10^{-4}$ & $6.4\times 10^{-4}$ & $6.5\times 10^{-4}$ & $6.5\times 10^{-4}$ & agreement \\
   & S2c & $0.9744$ & $0.437$ & $0.0015$ & $1.0$ & $0.0015$ & $0.0015$ & $0.0015$ & agreement \\
   & S3 & $0.9715$ & $0.439$ & $0.0268$ & $0.0105$ & $2.1$ & $0.0268$ & $0.0268$ & agreement \\
  \addlinespace[1.5pt]
\end{longtable}
\relax{}
\end{footnotesize}

\FloatBarrier

\section{Forward-solver details}
\label{app:forward}

This appendix gives the complete definitions of the convergence measures summarised in \cref{sec:forward:convergence} and the line-search and adaptive load-step rules used by the forward solver of \cref{sec:forward}.

\subsection{Convergence measures and element admissibility}
\label{app:forward:convergence}

At each Newton iteration, the finite-element equations produce a residual vector that measures the imbalance remaining in the current solution. For the mechanical problem, $\mR_{u}$ contains the unbalanced nodal forces at the independent displacement degrees of freedom. For the magnetic problem, $\mR_{\varphi}$ contains the imbalance in the discrete magnetic equilibrium equation at the independent magnetic-potential degrees of freedom. In this reduced formulation, the periodic constraints have already been applied, and each residual vector vanishes when its corresponding discrete equilibrium equation is satisfied.

The normalised residuals are defined as
\begin{equation}
\label{eq:newton-relres}
r_{\mathrm{mech}}^{(i)}
=
\frac{\left\|\mR_{u}^{(i)}\right\|_{2}}
     {\left\|\mR_{u}^{(0)}\right\|_{2}},
\qquad
r_{\mathrm{mag}}^{(i)}
=
\frac{\left\|\mR_{\varphi}^{(i)}\right\|_{2}}
     {\left\|\mR_{\varphi}^{(0)}\right\|_{2}},
\end{equation}
where $\left\|\cdot\right\|_{2}$ denotes the Euclidean norm of the global vector of nodal values, and the denominator is the residual norm at the beginning of the corresponding Newton solve. These quantities therefore measure the fraction of the initial imbalance that remains at iteration $i$. An absolute-residual criterion is applied in parallel, so that a solve is also accepted once its residual becomes negligible in absolute terms, which covers the case of an initial residual too small for the normalisation to be meaningful.

For the mechanical solve, a small force residual alone does not necessarily guarantee that the displacement has stopped changing. A remaining-correction estimate is therefore evaluated after an update has been accepted. The current mechanical tangent is used to calculate the displacement correction that another Newton iteration would produce:
\begin{equation}
\label{eq:remaining-correction}
\widetilde{\mK}_{uu}^{(i)}\,
\delta\widetilde{\uvec}_{\mathrm{rem}}^{(i)}
=
-\mR_{u}^{(i)},
\qquad
\delta\uvec_{\mathrm{rem}}^{(i)}
=
\bm{T}_{u}\,\delta\widetilde{\uvec}_{\mathrm{rem}}^{(i)}.
\end{equation}
Here, $\widetilde{\mK}_{uu}$ is the reduced mechanical tangent, and $\bm{T}_{u}$ reconstructs the full periodic displacement correction. The estimated correction $\delta\uvec_{\mathrm{rem}}$ is not added to the current displacement; its magnitude is used only as a convergence measure.

The magnitude of the estimated remaining correction is measured by
\begin{equation}
\label{eq:erem}
e_{\mathrm{rem}}^{(i)}
=
\frac{\left\|\delta\uvec_{\mathrm{rem}}^{(i)}\right\|_{2}}
     {\max\!\left(1, \left\|\uvec^{(i)}\right\|_{2}\right)},
\end{equation}
in which the unit floor in the denominator prevents the measure from being amplified when the displacement norm is small. Mechanical convergence requires a small force imbalance, measured by $r_{\mathrm{mech}}$, a negligible estimated displacement correction, measured by $e_{\mathrm{rem}}$, and an accepted step length not smaller than a prescribed fraction of the full Newton step, so that convergence cannot be declared on a heavily damped update.

Convergence of the individual magnetic and mechanical solves does not by itself guarantee convergence of their coupling. The outer staggered iteration is therefore monitored by comparing the solutions obtained in two successive magnetic--mechanical cycles:
\begin{equation}
\label{eq:stagger-measures}
e_{u}^{(k)}
=
\frac{\left\|\uvec^{(k)}-\uvec^{(k-1)}\right\|_{2}}
     {\left\|\uvec^{(k)}\right\|_{2}},
\qquad
e_{\varphi}^{(k)}
=
\frac{\left\|\phivec^{(k)}-\phivec^{(k-1)}\right\|_{2}}
     {\left\|\phivec^{(k)}\right\|_{2}}.
\end{equation}
The first quantity measures the relative change in displacement caused by the latest magnetic--mechanical cycle, while the second measures the corresponding change in magnetic potential. Both denominators are floored by a small reference value formed from the RVE size and the applied field, so that the measures remain well defined when either field is close to zero. The coupled solution is accepted only when both measures satisfy the prescribed staggered tolerance.

Geometric admissibility is checked independently through
\begin{equation}
\label{eq:jmin}
J_{\min}
=
\min_{e,g}\det\mF_{e,g}
>
J_{\lim},
\end{equation}
where the minimum is taken over all elements $e$ and quadrature points $g$. The determinant $J=\det\mF$ describes the local change in area. A zero or negative value indicates that an element has collapsed or inverted. The lower bound $J_{\lim}>0$ therefore prevents the acceptance of an invalid mesh. The residual, correction, staggered, and admissibility tolerances used in the calculations are collected in \cref{tab:forward-convergence}.

\subsection{Line search and adaptive load stepping}
\label{app:forward:loadstep}

The line-search parameter $\alpha$ scales an individual Newton correction, whereas the load increment $\Delta\lambda$ controls progress between successive loading states.

For a Newton correction $\Delta\bm{z}^{(i)}$, the line search evaluates
\begin{equation}
\label{eq:line-search}
\bm{z}_{\mathrm{trial}}
=
\bm{z}^{(i)} + \alpha\,\Delta\bm{z}^{(i)},
\qquad
0 < \alpha \leq 1,
\end{equation}
where $\bm{z}$ denotes the displacement or magnetic potential. Both solvers begin each iteration from the full correction, $\alpha = 1$. If the trial residual does not decrease sufficiently, $\alpha$ is halved and the trial is evaluated again. Mechanical trials must additionally satisfy the element-admissibility condition and must not reduce the smallest element Jacobian by more than a prescribed fraction of its current value. If no acceptable value is found within the permitted number of reductions, the mechanical solve fails and the current load-step attempt is rejected; the magnetic solve instead retains its best trial and continues, and any persistent failure is detected by its own convergence test.

After a coupled load step converges, the average magnetic Newton count per staggered cycle and the largest mechanical Newton count within the step are used to select the next load increment. With $\Delta\lambda_{n}=\lambda_{n}-\lambda_{n-1}$, where $\lambda$ represents the prescribed strain or magnetic-field parameter,
\begin{equation}
\label{eq:load-increment}
\Delta\lambda_{n+1}
=
\begin{cases}
\min\!\left(g\,\Delta\lambda_{n},\ \Delta\lambda_{\max}\right), & \text{easy step},\\[3pt]
\max\!\left(s\,\Delta\lambda_{n},\ \Delta\lambda_{\min}\right), & \text{demanding step},\\[3pt]
\Delta\lambda_{n}, & \text{otherwise}.
\end{cases}
\end{equation}
A step is classified as easy when both iteration counts remain below their easy thresholds and as demanding when either exceeds its hard threshold. Thus, $g>1$ increases the next increment after rapid convergence, whereas $0<s<1$ reduces it after a demanding step. If the current attempt fails, the solver restores $S_{n-1}$, halves the increment subject to $\Delta\lambda_{\min}$, and retries the same part of the loading path. A counter $n_{\mathrm{cut}}$ records the number of consecutive failed attempts at the same part of the path; it is incremented after each failure and reset once a step is accepted. The path is terminated, retaining the states already accepted, when either the reduced increment would fall below $\Delta\lambda_{\min}$ or $n_{\mathrm{cut}}$ reaches its limit $n_{\mathrm{cut}}^{\max}$.

\FloatBarrier

\section{Solution of the transposed coupled system}
\label{app:solver}

\begin{figure}[tbp]
\centering
\includegraphics[width=0.792\linewidth]{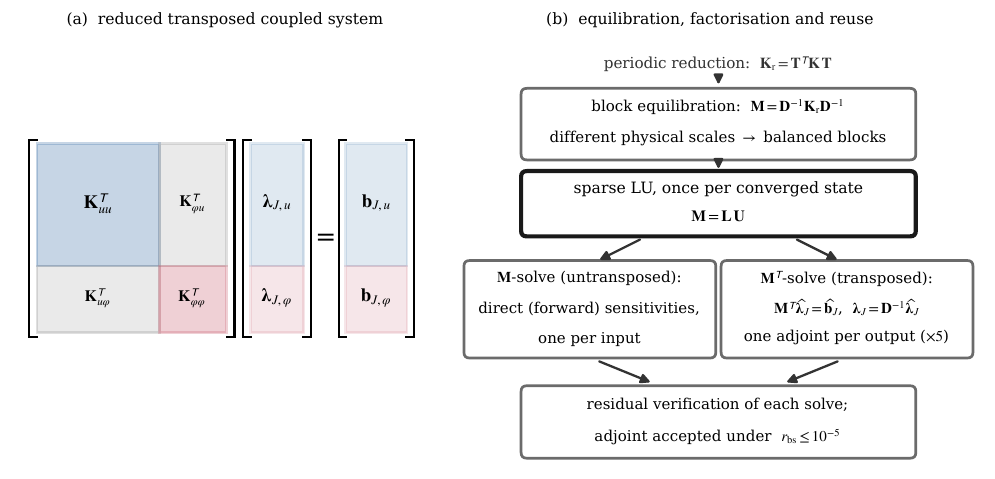}
\caption{Block-equilibrated sparse-LU solution of the coupled system: (a)~reduced transposed mechanical--magnetic system and (b)~one factorisation reused for the forward and adjoint solves, followed by block-scaled residual verification.}
\label{fig:adjoint-arch}
\end{figure}

After the periodic reduction, each output requires one solution of the transposed coupled system in \cref{eq:reduced-adjoint-formulation}, written here in block form as
\begin{equation}
\label{eq:adjoint-reduced}
\begin{bmatrix}
\bm{K}_{r,uu}^{\mathsf T}
&
\bm{K}_{r,\varphi u}^{\mathsf T}
\\
\bm{K}_{r,u\varphi}^{\mathsf T}
&
\bm{K}_{r,\varphi\varphi}^{\mathsf T}
\end{bmatrix}
\begin{bmatrix}
\bm{\lambda}_{J,u}
\\
\bm{\lambda}_{J,\varphi}
\end{bmatrix}
=
\begin{bmatrix}
\bm{b}_{J,u}
\\
\bm{b}_{J,\varphi}
\end{bmatrix},
\qquad
\bm{b}_{J}
=
\bm{T}^{\mathsf T}
\left(
\frac{\partial J}{\partial\bm{q}}
\right)^{\mathsf T}.
\end{equation}
Here, the subscripts $u$ and $\varphi$ denote the mechanical and magnetic-potential components, respectively. The reduced tangent matrix $\mK_{r}$ is fixed at each converged loading state, whereas the right-hand side $\bm{b}_{J}$ changes with the selected output. The coupled block structure is illustrated in \cref{fig:adjoint-arch}a.

The mechanical and magnetic equations have substantially different numerical scales because they represent different physical quantities. Direct factorisation of the unscaled system can therefore reduce the numerical accuracy of the smaller block. To balance the two fields, the reduced forward operator is equilibrated as
\begin{equation}
\label{eq:equilibration}
\bm{D}
=
\begin{bmatrix}
\sqrt{s_{u}}\,\bm{I}_{u} & \bm{0}
\\
\bm{0} & \sqrt{s_{\varphi}}\,\bm{I}_{\varphi}
\end{bmatrix},
\qquad
\bm{M}
=
\bm{D}^{-1}\mK_{r}\bm{D}^{-1},
\end{equation}
where $s_{u}$ and $s_{\varphi}$ are the mean absolute diagonal entries of the mechanical and magnetic blocks, respectively. Here, $\bm{I}_{u}$ and $\bm{I}_{\varphi}$ are identity matrices of the sizes of the mechanical and magnetic-potential blocks. Thus, one scaling factor is applied to all mechanical variables and another to all magnetic-potential variables, bringing the two blocks to comparable numerical magnitudes without changing the physical problem.

Defining the scaled adjoint variable and right-hand side as
\begin{equation}
\widehat{\bm{\lambda}}_{J}
=
\bm{D}\bm{\lambda}_{J},
\qquad
\widehat{\bm{b}}_{J}
=
\bm{D}^{-1}\bm{b}_{J},
\end{equation}
gives the equilibrated adjoint system
\begin{equation}
\bm{M}^{\mathsf T}
\widehat{\bm{\lambda}}_{J}
=
\widehat{\bm{b}}_{J}.
\end{equation}
The equilibrated matrix is factorised once per converged loading state using the SuperLU sparse direct solver with a fill-reducing ordering~\citep{Li2005},
\begin{equation}
\label{eq:lu-factor}
\bm{M}
=
\bm{L}\bm{U}.
\end{equation}
The internal row and column permutations used by the sparse solver are omitted from the notation for clarity. The transposed factors are then used to calculate each adjoint solution:
\begin{equation}
\label{eq:lu-adjoint-solve}
\bm{U}^{\mathsf T}\bm{w}_{J}
=
\widehat{\bm{b}}_{J},
\qquad
\bm{L}^{\mathsf T}
\widehat{\bm{\lambda}}_{J}
=
\bm{w}_{J},
\qquad
\bm{\lambda}_{J}
=
\bm{D}^{-1}
\widehat{\bm{\lambda}}_{J}.
\end{equation}
After the initial factorisation, each output requires only two triangular substitutions. The same LU factors are reused for all five output adjoints, while the factors without transposition are used for the forward-mode direct sensitivity systems. One factorisation therefore serves both differentiation methods at each loading state. The complete procedure is summarised in \cref{fig:adjoint-arch}b.

\FloatBarrier


\end{document}